\documentclass[11pt]{article}
\usepackage{graphicx}
\usepackage{parskip}
\usepackage[T1]{fontenc}
\usepackage{lmodern}
\usepackage{etoolbox}
\usepackage[usenames,dvipsnames,table]{xcolor}
\usepackage[hmargin=1in,vmargin=1in]{geometry}
\usepackage{babel}
\usepackage[labelsep=period]{caption}
\usepackage{subcaption}
\usepackage{amsmath,amsfonts,amsthm,amssymb}
\usepackage{dsfont}
\usepackage{setspace}
\usepackage{float}
\usepackage[section]{placeins}
\usepackage{pgfplots}
\usepackage{array}
\usepackage{xurl}
\usepackage[authoryear,longnamesfirst]{natbib}
\usepackage{algorithm,algpseudocode}
\usepackage{booktabs}
\usepackage{scrextend}
\usepackage[norule,hang]{footmisc}
\usepackage{ragged2e}
\justifying
\usepackage[affil-it]{authblk}

\deffootnote[1em]{1em}{1em}{\textsuperscript{\thefootnotemark}\,}
\usepackage[colorlinks=true,linkcolor=NavyBlue,filecolor=NavyBlue,
citecolor=NavyBlue,urlcolor=NavyBlue]{hyperref}
\usepackage{microtype}
\makeatletter
\pretocmd{\@sect}{\singlespacing}{}{}
\pretocmd{\@ssect}{\singlespacing}{}{}
\apptocmd{\@sect}{\setstretch{1.2}}{}{}
\apptocmd{\@ssect}{\setstretch{1.2}}{}{}
\makeatother
\def\arraystretch{1.3}
\allowdisplaybreaks[2]

\newtheorem{thm}{\protect\theoremname}
\newtheorem{assumption}[thm]{\protect\assumptionname}
\theoremstyle{remark}
\newtheorem{rem}[thm]{\protect\remarkname}
\theoremstyle{definition}
\newtheorem{defn}[thm]{\protect\definitionname}
\theoremstyle{plain}
\newtheorem{lem}[thm]{\protect\lemmaname}
\theoremstyle{definition}
\newtheorem{example}[thm]{\protect\examplename}
\providecommand{\assumptionname}{Assumption}
\providecommand{\definitionname}{Definition}
\providecommand{\lemmaname}{Lemma}
\providecommand{\examplename}{Example}
\providecommand{\remarkname}{Remark}
\providecommand{\theoremname}{Theorem}

\pgfplotsset{compat=1.18}
\begin{document}

\title{Demand Analysis with Coarse Sales Data\thanks{We are grateful to Michael Dickstein, Guillaume Fr\'{e}chette and Daniel Wilhelm for helpful advice and discussions. We also thank participants at the NYU Stern Industrial Organization workshop, NYU Econometrics workshop, LMU-Todai Econometrics workshop and EARIE 2026 for useful comments and feedback.}}
\author{Guido Deiana\thanks{New York University, email: \texttt{guido.deiana@nyu.edu}}, Kenneth Lai\thanks{Ludwig-Maximilians-Universität München, email: \texttt{h.lai1@lmu.de}}}
\date{December 14, 2026}

\maketitle

\begin{abstract}
\noindent In many applications of discrete-choice demand models, product characteristics are widely available but exact sales are not, and the data provide only bounds on true market shares. Examples include rankings of best-selling products on a platform; sales reported jointly for groups of products; and unreported shares of fringe products. This paper proposes a framework for estimating discrete-choice demand models, including nested and random-coefficient logit models, where the data restrict the shares in each market to a set defined by linear restrictions. We characterize the sharp identified set of the demand parameters consistent with coarse data with moment inequalities and provide a computational method for inference.
The method can incorporate endogenous product characteristics such as prices and can include exactly observed shares for tighter identification. In simulations, the confidence sets attain correct coverage with meaningful bounds, while commonly applied approaches often under-cover the true parameters.
\end{abstract}
\newpage

\section{Introduction}

In discrete-choice demand models, consumers observe product characteristics and choose their preferred product among available options. Market-level data are used to obtain estimates of how product characteristics influence consumer utilities and purchasing decisions. However, standard methods require data on exact product sales. First, sales are combined with market size estimates to obtain market shares. Then, under a structural choice model, market shares are inverted into the average utility that each consumer gets from each product. Finally, mean utilities are regressed onto product characteristics to estimate consumer tastes.

In many empirical settings, data on product characteristics are publicly available and precise, while data on product sales are often coarse or unavailable altogether. In applications, when such issue arises, researchers often proceed by removing uncertainty about market-shares before estimating demand models with standard procedures. While such approaches preserve point identification, the resulting demand estimates can be biased. The bias stemming from incorrect market shares can be substantial and has unknown sign.\footnote{This was already noted in \citet{berry1994estimating}.}

Three prominent cases illustrate this problem and the approaches used to address it. If the researcher does not know the exact market shares but knows a ranking of the most to least sold product, a power law is typically used to impute shares given the ranking of each product, a method first proposed by \citet{chevalier2003measuring} and \citet{brynjolfssonHuSmith2003ConsumerSurplus}. Market shares may also be reported at a more aggregate level than the products among which consumers choose. For example, the data may report the total sales of a car model, while its versions differ in price and engine power. A common approach treats the car model as a single product with market share being the reported total \citep[Examples include][]{chu2010effect, crawford2012welfare, grieco2024evolution}.\footnote{An alternative keeps the versions as separate products but assumes that they share the same unobserved quality, so that the reported total determines the share of each version, such as in \citet{crawford2019quality, elliott2025market}.} If the shares of most products are observed but there are some fringe products whose market share is too small to provide an accurate representation of the exact choice probability, researchers may absorb these products into the outside option or pool them into a single composite product \citep[this approach is used for instance in][]{wang2022bank, bollinger2026sustainable}.

We propose a common framework to estimate demand when the set of feasible market shares can be represented by a system of linear inequalities. The framework is applicable to the most commonly used demand systems \citep{berry1994estimating, BerryLevinsohnPakes1995}, and accommodates endogenous product characteristics when instrumental variables are available. The approach trades point identification for robustness: it uses only the information implied by coarse data without imposing additional assumptions on the data-generating process. This setting is closely related to the interval regression approach of \citet{ManskiTamer2002}, with the vector of mean utilities as the partially observed outcome. It differs in two aspects: the data restrict the shares of all products jointly, and mean utilities are a nonlinear function of these shares, so that the set of utilities consistent with the data is nonconvex.

The identification argument involves three steps. First, the restrictions on sales and the observed outside share restrict the vector of market shares to a set that can be described by linear inequalities. Any observed market share can be used as an additional restriction to tighten the set of feasible shares. In the ranking case, higher ranked products have higher market shares than lower ranked ones; in the grouped share case, sales of some individual products are unobserved but must add to the known group total; in the fringe products case, market shares below a known threshold are censored. Second, the demand inversion maps every feasible market share vector into a vector of feasible mean utilities. The set containing all feasible mean utilities is complex and non-convex.
Third, a parsimonious representation of the set of mean utilities is constructed using its support functions representation. Combined with the standard instrument orthogonality condition, this allows us to obtain an identified set of parameter values described by conditional moment inequalities.

The use of moment inequalities leads to a computationally tractable way to bound demand parameters. In comparison, a naïve approach that repeatedly estimates the demand model by selecting one collection of feasible shares across markets in each iteration requires computation over a grid where the underlying dimension equals to the number of markets time the number of products per market, which is computationally infeasible for any reasonably sized sample. Using the moment inequality approach not only leads to computational feasibility, but also ensures that the inference approach can follow standard econometric methodologies. The moment inequalities involve the support functions of feasible utility sets, which can be computed efficiently. In the simple logit model and when the share restriction takes a certain separable form, the support function of these sets in any direction can be obtained as the solution of a convex optimization problem. In other cases, we approximate the support functions by inverting demand on a finite set of sampled shares. As the number of sampled points increases, the approximation becomes more accurate.

The moment inequalities obtained describe the sharp identified set, i.e., the set of parameter values consistent with available coarse data. Although the collection of support functions describes a superset of the feasible set of mean utilities, results from random set theory \citep{BMM2011} imply no information is lost when we use support functions of the set of mean utilities instead of the set itself. Practically, this means that the method obtains bounds around the true demand coefficients that are consistent with the observed market shares restrictions, and rejects any point that is not consistent with the data. For inference, we turn the conditional moment inequalities into a finite collection of unconditional moment inequalities, using direction functions of the product characteristics whose number grows with the number of markets. We then compute confidence sets for the demand coefficients by test inversion, using the test developed by \citet{chernozhukov2018many}.

We evaluate the method in Monte Carlo simulations. In the simple logit model, with 20 or 50 products, 50 to 200 markets, and 0\%, 10\%, or 50\% of shares observed, our 95\% confidence sets contain the true parameter between 91 and 100 times out of 100, and observing some exact shares substantially reduces their size. In the random-coefficient logit model, we compare our method with the power-law imputation proposed by \citet{chevalier2003measuring}, with 50 products, 100 markets, and either 15 or 35 observed shares per market. We allow endogenous prices, and test three types of instruments common in the literature. We show that imputation biases the coefficient estimates even when the demand model is correctly specified. The imputation confidence sets are smaller than ours, but because of this bias, they contain the true parameter less often than the nominal level, while the confidence sets we obtain systematically contain the true parameter and become tighter as the number of observed shares increases.

The rest of the paper is organized as follows. Section~\ref{sec:identif} presents the model and the identification argument, Section~\ref{sec:statistical_inference} the inference procedure, Section~\ref{sec:computational_characterization} the computation of support functions, and Section~\ref{sec:simulations} the Monte Carlo simulations. The last section concludes.

\textbf{Related literature.} In standard logit, nested-logit, and random-coefficients demand models, product-level shares provide the empirical counterpart to model-implied choice probabilities \citep{berry1994estimating, BerryLevinsohnPakes1995, dube2012improving, conlon2013empirical}. A growing literature studies settings in which observed shares are an imperfect proxy for the relevant structural shares \citep{gandhi2023estimating, hortaccsu2023demand}, and more generally the identification of demand models from aggregate data \citep{berry2013connected, berry2014identification}. We study identification and estimation in a distinct but empirically common form of aggregate data, in which the data restrict market shares to a set of feasible vectors.

For rankings, besides the imputation methods referenced above, the closest paper to ours is \citet{bajari2008evaluating}, who also consider demand estimation from market-share rankings but take a distinct, maximum-score approach. Differently from their approach, we characterize all demand parameters consistent with observed rankings to find demand parameters. As a by-product, our framework applies to a wider set of empirical relevant models, like the random-coefficient logit models, and we also easily accommodate the empirically important data setting of rankings and a small number of observed shares, using the cardinal information of observed shares for tighter identification. Relative to power-law imputation, our method does not need additional assumptions about the distribution of unobserved shares, and it shows what can be learned from share rankings alone and how much information observed shares add. Relative to applications with aggregate shares \citep{crawford2012welfare, crawford2019quality, grieco2024evolution, elliott2025market}, our framework uses the aggregate share as a linear restriction while keeping every product as a separate alternative with its own unobserved quality. Partial identification in demand estimation has been considered in a different setting by \citet{gandhi2023estimating,bugni2026demand}. The setting of \cite{gandhi2023estimating} concerns the issue that empirically observed market shares can be zero. To handle this, they propose bounds for the theoretical choice probabilities and from there derive moment inequalities for the demand parameters. \cite{bugni2026demand} instead propose a partial identification approach to estimate demand when the outside share can be bounded. Different from their setting and approach, we consider all simultaneous bounds on the entire market-share vector consistent with observed data.

We also complement recent papers that consider partial identification of general classes of models defined by moment conditions with missing or incomplete data, e.g., \cite{franguridi2025generalized,fankhauser2026sharp}. These papers and ours share the support function approach for sharp identification instigated by \cite{BMM2011}, although we consider cases of incomplete data not covered by their framework and methodology.  We also relate to a growing body of literature that applies partial identification to dispense with assumptions that economic theory is silent on; see the surveys by \citet{Ho_Rosen_2017} and \citet{kline2021moment}. In particular, our work relates to notable applications in discrete-choice environments, including ones in trade \citep{dickstein2018exporters}, healthcare \citep{dickstein2025patient}, and migration \citep{porcher2024measuring}. While previous applications in this literature are mostly focused on relaxing behavioral assumptions in economic models, this paper is concerned with using partial identification tools to solve widespread measurement error problems in demand estimation.

\section{Model}\label{sec:model}

The market has $J$ products labeled $1$ through $J$ and an outside good labeled $0$. Each product $j$ has a vector of observed characteristics $x_{j}\in\mathbb{R}^{K}$ and an unobserved characteristic $\xi_{j}\in\mathbb{R}$, which can be interpreted as a combination of unobserved product attributes and aggregate demand shocks. We collect them in the $J\times K$ matrix $X:=(x_{1},\dots,x_{J})'$ and the vector $\xi:=(\xi_{1},\dots,\xi_{J})'$. Consumer $i$ has an unobserved taste vector $\zeta_{i}\in\mathbb{R}^{K}$ and idiosyncratic taste shocks $\varepsilon_{i}:=(\varepsilon_{i0},\dots,\varepsilon_{iJ})'$, which are independent of each other and of $(X,\xi)$, and are independent and identically distributed across consumers. The distribution $P_{\varepsilon}$ of $\varepsilon_{i}$ is known, and the distribution $G_{\rho}$ of $\zeta_{i}$ is known up to a finite-dimensional parameter $\rho\in\mathbb{R}^{L}$, which we refer to as the nonlinear parameters. The utility of consumer $i$ from product $j$ is
\begin{equation}
u_{ij}=x_{j}'(\beta+\zeta_{i})+\xi_{j}+\varepsilon_{ij},\label{eq:utility}
\end{equation}
where the utility of the outside good is $u_{i0}=\varepsilon_{i0}$. Each consumer buys the product with the highest utility. Utility depends on $\beta$ and $\xi$ only through the mean utilities $\delta_{j}^{*}:=x_{j}'\beta+\xi_{j}$. The number of consumers is large enough that sampling variation in market shares can be ignored, so the market share of each product equals the probability that it is chosen.
\[
\sigma_{j}(\delta;X,\rho):=\Pr\big(\delta_{j}+x_{j}'\zeta_{i}+\varepsilon_{ij}\geq\delta_{k}+x_{k}'\zeta_{i}+\varepsilon_{ik}\text{ for all }k=0,1,\dots,J\big),\qquad j=1,\dots,J,
\]
with $\delta_{0}=0$ and $x_{0}=0$, where the probability is over $\zeta_{i}$ and $\varepsilon_{i}$ conditional on $X,\delta$. The demand map $\sigma:=(\sigma_{1},\dots,\sigma_{J})'$ is known up to $\rho$.\footnote{When $\zeta_{i}=0$ and $\varepsilon_{i}$ has independent standard Gumbel components, $\sigma$ is the logit demand map $\sigma_{j}(\delta)=\exp(\delta_{j})/\big(1+\sum_{k=1}^{J}\exp(\delta_{k})\big)$, which does not depend on $X$.} The true inside shares are
\[
s^{*}=(s^{*}_{1},\dots,s^{*}_{J}):=\sigma(\delta^{*};X,\rho),
\]
and the true outside share is $s^{*}_{0}=1-\sum_{j=1}^{J}s_{j}^{*}$. For each $(X,\varrho)$, the demand map is invertible in $\delta$, and we denote its inverse by $\sigma^{-1}(\cdot\,;X,\varrho)$. The parameters of interest are the linear parameters $\beta$ and the true nonlinear parameters $\rho$.

The true inside shares $s^{*}$ are not observed. In each market, we observe the outside share $s^{*}_{0}$, the characteristics $X$, and data on sales that restrict shares through a finite system of linear equalities and inequalities. The set of feasible shares ${\cal S}$ is the set of vectors that are nonnegative, sum to $1-s^{*}_{0}$, and satisfy these restrictions. It is random because both $s^{*}_{0}$ and the data on sales vary across markets. We maintain that the restrictions are correct, that is, $\Pr(s^{*}\in{\cal S})=1$.
We show three examples of cases in which market shares are not perfectly observed, but data restricts $\mathcal S$ through linear restrictions.

Finally, the $J \times K$ matrix $X$ includes both exogenous and endogenous product attributes. Since prices or other observable characteristics could be correlated with the unobserved $\xi$, we assume that there exists a set of instrumental variables $z_j,j=1,\dots,J$, such as exogenous characteristics and exogenous cost shifters, such that $\mathbb E[\xi | Z] = 0$, where $Z$ is the $J \times L \; (L \geq K)$ matrix of instrumental variables that collects $z_j$ as its row vectors. \footnote{One may also work with the stronger set of restrictions $E[\xi | Z]=0$.}

\subsection{Examples of coarse sales data}
While several settings could display the specific structure proposed for the missing data, we focus on three which are particularly common in the literature.

\textbf{Case 1: grouped products.} The true shares $s_{j}^{*}$ of a subset of products $j\in{\cal J}^{o}$ are observed, together with the total share $s_{g}^{*}:=\sum_{j\in{\cal J}_{g}}s_{j}^{*}$ of a group of products ${\cal J}_{g}$, but not the exact share of any product in ${\cal J}_{g}$. The characteristics $x_{j}$ of every product, including those in ${\cal J}_{g}$, are observed. The set of feasible shares is
\[
{\cal S}:=\Big\{ s\in\mathbb{R}^{J}:\;s_{j}\geq0\;\forall j,\quad\sum_{j=1}^{J}s_{j}=1-s^{*}_{0},\quad s_{j}=s_{j}^{*}\;\forall j\in{\cal J}^{o},\quad\sum_{j\in{\cal J}_{g}}s_{j}=s_{g}^{*}\Big\}.
\]
Similar restrictions apply with several groups ${\cal J}_{1},\dots,{\cal J}_{G}$, one equality for each group. For example, with $J=4$ and two groups ${\cal J}_{A}=\{1,2\}$ and ${\cal J}_{B}=\{3,4\}$, such as two car models with two trims each, the restrictions are $s_{1}+s_{2}=s_{A}^{*}$, $s_{3}+s_{4}=s_{B}^{*}$, and $s_{j}\geq0$ for every $j$, with $s_{A}^{*}+s_{B}^{*}=1-s^{*}_{0}$. The restrictions fix the share of each group but leave its split between the products unrestricted: $s_{1}$ can take any value in $[0,s_{A}^{*}]$, with $s_{2}=s_{A}^{*}-s_{1}$. In the simple logit, the mean utilities of the products in group $A$ satisfy $\log\big(\exp(\delta_{1})+\exp(\delta_{2})\big)=\log(s_{A}^{*}/s^{*}_{0})$, so the group share determines only this aggregate of the two mean utilities, and not each of them. When ${\cal J}^{o}$ and ${\cal J}_{g}$ contain all products, the group restriction is implied by the adding-up restriction and the observed shares, since $s_{g}^{*}=1-s^{*}_{0}-\sum_{j\in{\cal J}^{o}}s_{j}^{*}$. In this case, the information in the data is that the shares of the products in ${\cal J}_{g}$ are nonnegative and sum to $s_{g}^{*}$, while each product keeps its own characteristics and its own unobserved quality.

\textbf{Case 2: rankings.} The exact market shares of products are unobserved; however, a ranking of products is available. The ranking lists products in the order of which one sells more and can be written as a system of interdependent linear inequalities. Denote the ranking of product $j$ as $r_j$: $r_{j}<r_{k}$ if and only if $s_{j}^{*}\geq s_{k}^{*}$. The set of feasible shares follows naturally as:
\[
{\cal S}:=\Big\{ s\in\mathbb{R}^{J}:\;s_{j}\geq0\;\forall j,\quad\sum_{j=1}^{J}s_{j}=1-s^{*}_{0},\quad s_{j}\geq s_{k} \iff r_{j}<r_{k}\Big\}.
\]
For example, with $J=3$ and ranks $r_{2}<r_{1}<r_{3}$, the restrictions are $0\leq s_{3}\leq s_{1}\leq s_{2}$ and $s_{1}+s_{2}+s_{3}=1-s^{*}_{0}$. The restrictions imply that the product ranked $k$th has a share of at most $(1-s^{*}_{0})/k$. When the shares $s_{j}^{*}$ of a subset of products $j\in{\cal J}^{o}$ are also observed and are known up to upper and lower bounds $\underline{s}^*_j, \overline{s}^*_j$ for products in $j\in{\cal J}^{b}$, the ranking constraints described in the previous display is intersected with $\{s:s_{j}=s_{j}^{*}\;\forall j\in{\cal J}^{o}, s_{j}\in [\underline{s}^*_j, \overline{s}^*_j] \;\forall j \in {\cal J}^b\}$.

\textbf{Case 3: censoring.} The data reports the share of a product only when it is at least a known threshold $\bar{s}$, and is unreported otherwise. For example, when a market has $n$ consumers and sales below $\kappa$ units are not reported, $\bar{s}=\kappa/n$. Let ${\cal J}^{z}$ denote the products with unreported share; the shares $s_{j}^{*}$ of the other products are observed. The set of feasible shares is
\[
{\cal S}:=\Big\{ s\in\mathbb{R}^{J}:\;\sum_{j=1}^{J}s_{j}=1-s^{*}_{0},\quad s_{j}=s_{j}^{*}\;\forall j\notin{\cal J}^{z},\quad0\leq s_{j}\leq\bar{s}\;\forall j\in{\cal J}^{z}\Big\}.
\]
For example, with $J=3$, the share $s_{1}^{*}$ of product 1 is reported, and products 2 and 3 are reported as zero, the restrictions are $s_{1}=s_{1}^{*}$, $s_{2}+s_{3}=1-s^{*}_{0}-s_{1}^{*}$, and $0\leq s_{2},s_{3}\leq\bar{s}$. The two censored products share the unreported total $m:=1-s^{*}_{0}-s_{1}^{*}$, and each has at most $\bar{s}$, so that each also has at least $m-\bar{s}$: the share of each censored product lies in $[\max\{0,m-\bar{s}\},\bar{s}]$. When the unreported total is close to its largest possible value $2\bar{s}$, both censored shares are close to the threshold, and setting them to zero or to a small positive number would be far from the truth. Since the outside share and the reported shares are exact, the censored products must add up to the known total $1-s^{*}_{0}-\sum_{j\notin{\cal J}^{z}}s_{j}^{*}$, and each of them is less than $\bar{s}$. Unlike dropping the zeros or replacing them with a small positive number, these restrictions hold in every market, and they can be combined with rankings or group totals in the same market.\footnote{ Zeros generated by the sampling of consumers, as in \citet{gandhi2023estimating}, are different, because no bound on the share of a product with zero sales holds in every market}

\section{Partial identification of demand parameters}

\label{sec:identif} We discuss how to identify demand parameters using the restriction that $s^{*}\in\mathcal{S}$, that the true share lies in the set of feasible shares implied by coarse sales data. The data on sales enter the analysis only through the set of feasible shares ${\cal S}$, so the results of this section apply to each of the cases described in the previous section. The true share vector $s^{*}$ is observationally equivalent to any other share vector that lies almost surely in ${\cal S}$, each of which may be generated by different demand parameters than the truth $(\beta,\rho)$; hence, these parameters are only partially identified. The sharp identified set is defined as
\begin{equation}
\Theta_{\mathrm{sharp}}:=\Big\{(b,\varrho)\in\mathbb{R}^{K+L}:\;\exists\;s:\Pr(s\in{\cal S})=1\text{ and }\mathbb{E}\big[\sigma^{-1}(s;X,\varrho)-Xb\bigm| Z\big]=0\text{ a.s.}\Big\}.\label{eq:sharp_set}
\end{equation}
In words, this set contains all vectors of linear and nonlinear parameters such that there exists a random vector of market shares $s$, consistent with the data in every market, whose implied mean utilities satisfy the moment condition. We first show that $\Theta_{\mathrm{sharp}}$ can be described by moment inequalities, and then we discuss the source of identification in each example of coarse data described in the previous section.

\subsection{Characterization of the sharp identified set by moment inequalities}

\begin{figure}[htbp]
    \centering
    \begin{subfigure}[t]{.31\textwidth}
        \centering
        \includegraphics[width=\linewidth]{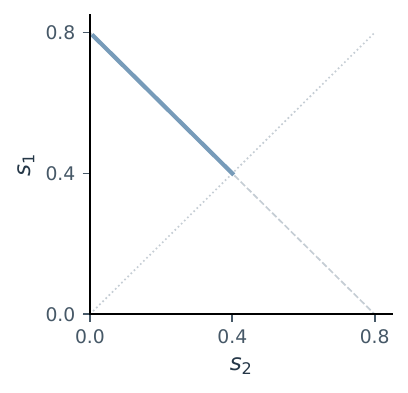}
        \caption{Feasible shares $\mathcal{S}$}
        \label{fig:restrictions_a}
    \end{subfigure}\hfill
    \begin{subfigure}[t]{.31\textwidth}
        \centering
        \captionsetup{justification=centering}
        \includegraphics[width=\linewidth]{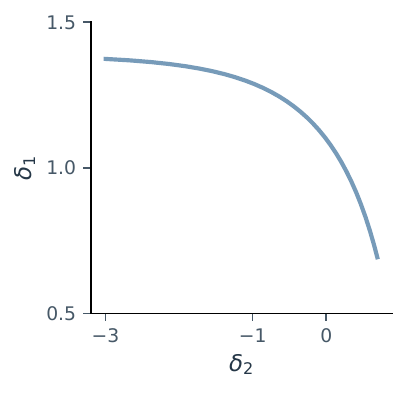}
        \caption{Feasible mean utilities $\mathcal{D}$}
        \label{fig:restrictions_b}
    \end{subfigure}\hfill
    \begin{subfigure}[t]{.31\textwidth}
        \centering
        \captionsetup{justification=centering}
        \resizebox{\linewidth}{!}{\begin{tikzpicture}[baseline=(current bounding box.south),
    font=\sffamily\fontsize{10}{12}\selectfont]
    \definecolor{restrictionblue}{RGB}{119,155,186}
    \definecolor{supportu}{RGB}{177,111,45}
    \definecolor{supportv}{RGB}{77,116,94}
    \definecolor{supportminusu}{RGB}{133,98,153}
    \definecolor{supportminusv}{RGB}{176,82,86}
    \path[use as bounding box]
        (0,0) rectangle (195.59952bp,188.39952bp);
    \begin{scope}[overlay]
    \begin{axis}[
        at={(43.2bp,37.2bp)}, anchor=south west,
        width=144bp, height=139bp, scale only axis,
        xmin=-3.2, xmax=0.9, ymin=0.5, ymax=1.5,
        enlargelimits=false,
        axis lines=left, axis line style={-, line width=0.8bp},
        tick align=outside, tick style={line width=0.8bp},
        xtick={-3,-1,0}, ytick={0.5,1,1.5},
        tick label style={text=black!65},
        xlabel={$\delta_2$}, ylabel={$\delta_1$},
        label style={font=\fontsize{14}{16}\selectfont},
        clip=true]
        \addplot[supportu, dashed, line width=0.9bp,
            domain=-3.2:0.9, samples=2]
            {ln(3.75) - (0.05/0.75)*(x-ln(0.25))};
        \addplot[supportv, dashed, line width=0.9bp,
            domain=-3.2:0.9, samples=2]
            {ln(2.5) - (0.30/0.50)*(x-ln(1.5))};
        \addplot[supportminusu, dashed, line width=0.9bp,
            domain=-3.2:0.9, samples=2]
            {ln(2) - (0.05/0.75)*(x-ln(2))};
        \addplot[supportminusv, dashed, line width=0.9bp,
            domain=-3.2:0.9, samples=2]
            {ln(3.95) - (0.30/0.50)*(x-ln(0.05))};
        \addplot[restrictionblue, line width=1.8bp,
            domain=0.01:0.4, samples=201, variable=\t]
            ({ln(\t/0.2)}, {ln((0.8-\t)/0.2)});
        \draw[->, supportu, line width=0.8bp]
            (axis cs:-1.3,1.316003) -- (axis cs:-1.147464,1.462083)
            node[below right, inner sep=1pt] {$u$};
        \draw[->, supportv, line width=0.8bp]
            (axis cs:0.31,0.973570) -- (axis cs:0.74,1.019350)
            node[above, inner sep=2pt] {$v$};
        \draw[->, supportminusu, line width=0.8bp]
            (axis cs:-0.75,0.789357) -- (axis cs:-0.902536,0.643277)
            node[below left, inner sep=1pt] {$-u$};
        \draw[->, supportminusv, line width=0.8bp]
            (axis cs:-2.35,0.986276) -- (axis cs:-2.78,0.940496)
            node[below, inner sep=2pt] {$-v$};
    \end{axis}
    \end{scope}
\end{tikzpicture}}
        \caption{Supporting-hyperplane inequalities}
        \label{fig:restrictions_c}
    \end{subfigure}
    \par\smallskip
    \begin{minipage}{\textwidth}
        \footnotesize
        \textit{Note:} The blue segment in panel~\ref{fig:restrictions_a} is $\mathcal{S}=\{(s_1,s_2):s_1+s_2=1-s_0^*,\; s_1\geq s_2\geq\epsilon\}$, with $s_0^*=0.2$ and $\epsilon=0.01$. Panel~\ref{fig:restrictions_b} maps these shares to mean utilities using $\delta_j=\log(s_j/s_0^*)$. Panel~\ref{fig:restrictions_c} retains the same feasible utility curve. Its dashed lines are supporting hyperplanes $\{\delta: w'\delta=h_{\mathcal{D}}(w)=\sup_{d \in \mathcal{D}}w'd\}$ for $w\in\{u,v,-u,-v\}$; the arrows show their outward normal directions. Every feasible utility vector satisfies $w'\delta\leq h_{\mathcal{D}}(w)$ for each of these four directions.
    \end{minipage}
    \caption{Share Restrictions and Supporting-Hyperplane Inequalities}
    \label{fig:restrictions}
\end{figure}

Although the true share vector $s^{*}$ is not observed, the data restrict $s^{*}$ to the subset ${\cal S}$ of the unit simplex in $\mathbb{R}^{J}$ where ${\cal S}$ takes different forms but can always be described by linear inequalities. The true mean utility vector $\delta^{*}=X\beta+\xi$ maps to $s^*$ via the demand model $\sigma(\delta^*;X,\rho)=s^*$; therefore, the inclusion of $s^*$ in $\mathcal{S}$ implies the inclusion of $\delta^*$ in the preimage $\sigma^{-1}({\cal S};X,\rho)=:{\cal D}(X,\rho)$, which is the feasible set of mean utilities consistent with feasible shares $\mathcal{S}$. That is:
\begin{equation}
\delta^* = X\beta+\xi\in{\cal D}(X,\rho) \text{ a.s.}.
\label{eq: D-inclusion}
\end{equation}
To transform this set inclusion into inequalities, consider supporting hyperplanes of ${\cal D}(X,\rho)$. Each supporting hyperplane yields an inequality that elements in ${\cal D}(X,\rho)$ must satisfy, namely that ${\cal D}(X,\rho)$ lies on one side of the half-space created by the supporting hyperplane. More precisely, for every direction $u\in\mathbb{R}^{J}$, we have that $\delta \in {\cal D}(X,\rho)$ implies $u'\delta \leq \sup_{d\in{\cal D}(X,\rho)}u'd$. Figure~\ref{fig:restrictions} illustrates the feasible shares and mean utilities in a simple logit model, together with four supporting hyperplanes and the inequalities they induce. The level of the hyperplane is quantified by $\sup_{d\in{\cal D}(X,\rho)}u'd$, also known as the support function. We define it by $h_{{\cal D}(X,\rho)}(u):=\sup_{d\in{\cal D}(X,\rho)}u'd.$
Thus, the set inclusion (\ref{eq: D-inclusion}) implies the continuum of inequality restrictions
\[
u'\delta^*=u'(X\beta+\xi)\leq h_{{\cal D}(X,\rho)}(u) \quad \forall  u \in \mathbb{R}^{J} \quad \text{a.s.}.
\]
Then, by applying the conditional mean independence condition of the instruments $\mathbb{E}\big[\xi\bigm| Z\big]=0$, the true parameters $(\beta,\rho)$ satisfy the moment inequalities
\[
u'\mathbb{E}[X\mid Z]\beta\leq\mathbb{E}\big[h_{{\cal D}(X,\rho)}(u)\bigm|
Z\big]\quad\forall u\in\mathbb{R}^{J}\text{ a.s.}.
\]
We collect all values of $(b,\varrho)$ that satisfy these inequalities in the set $\Theta_{{\rm ineq}}$ defined as
\begin{equation}
\Theta_{{\rm ineq}}:=\bigg\{\:(b,\varrho)\::\:u'\mathbb{E}[X\mid Z]b\leq\mathbb{E}\big[h_{{\cal D}(X,\varrho)}(u)\bigm| Z\big],\:\forall u\in\mathbb{R}^{J}\text{ a.s.}\bigg\}.\label{eq:identified_set}
\end{equation}

The complete set of supporting-hyperplane inequalities of $\cal{D}$ characterizes its closed convex hull $\overline{\rm co}\mathcal{D}$.\footnote{That is, $\overline{\rm co}\mathcal{D} = \{d \in \mathbb{R}^J : u'd \leq h_{\mathcal{D}}(u) \; \forall u \in \mathbb{R}^J \}$ } Notice that while $\delta \in \mathcal D \implies \delta \in \overline{\rm co}\mathcal{D}$, the reverse is not true: the closed convex hull of $\mathcal{D}$ is a strict superset of $\mathcal{D}$ in our setting. Thus, the identification approach can also be viewed as using the looser restriction $\delta^* \in \overline{\rm co}\mathcal{D}$ instead of \ref{eq: D-inclusion}. Despite this apparent slack, results from \cite{BMM2011} imply that $\Theta_{{\rm ineq}}$ is in fact equivalent to the sharp identified set $\Theta_{\mathrm{sharp}}$ under weak assumptions.

\begin{thm}
\label{thm:sharpness} Let $\Theta_{\mathrm{sharp}}$ be the sharp identified set defined in \eqref{eq:sharp_set}, and let $\Theta_{{\rm ineq}}$ be the set defined in \eqref{eq:identified_set}. Under Assumption~\ref{ass:model}, it holds $\Theta_{\mathrm{sharp}}=\Theta_{{\rm ineq}}$.
\end{thm}

A simplified and heuristic discussion is useful to see how using the convex hull of ${\cal D}$ retains sharpness of the demand parameter bounds. First, assume $\rho$ is known and looking at the definition \ref{eq:identified_set} of the sharp identified set, a parameter value $b$ is included in there whenever there exists a valid imputation rule $d$ with $\mathbb{E}[d|Z]=\mathbb{E}[X|Z]b$. Thus the information from $\mathcal{D}$ that matters for identification is the collection $\{\mathbb{E}[d|Z]:d \text{ compatible with } \mathcal{D}\}$.
To see that this set is unchanged if ${\cal D}$ is replaced by its convex hull, let $d_1 = \sigma(s_1; X, \rho), d_2 = \sigma(s_2; X, \rho)$ be two different random variables representing feasible missing utilities, induced by different selections of feasible shares $s_1, s_2 \in \mathcal S$. These selections can be thought of as different ways of imputing for missing shares. By construction, we have $d_1, d_2 \in \mathcal D$. Then consider a randomization rule that mixes between $d_1$ and $d_2$ with probability $\lambda$ and $1-\lambda$ respectively. Note that the rule then has conditional mean $\lambda \mathbb{E}[d_1|Z] + (1-\lambda) \mathbb{E}[d_2|Z]$, which equals to $\mathbb E[\lambda d_1 + (1 - \lambda) d_2 | Z]$. If all selection rules with $\lambda \in [0,1]$ are valid, when calculating the expectations of $d$ conditional on $Z$ we can therefore consider not only all points in $\mathcal D$, but all possible convex combinations of points in $\mathcal D$.

The precise statements and the discussion of Assumption~\ref{ass:model} and the proof of Theorem \ref{thm:sharpness} are deferred to Appendix ~\ref{sec:sharpness}. There are two main requirements. First, there exists a lower bound $\epsilon>0$ of every market share in $\mathcal{S}$. This is to rule out degenerate cases where some products have negative infinity utility and zero market share. $\epsilon$ can be chosen to be an arbitrarily small positive number.\footnote{In the simulations we set $\epsilon = 10^{-6}$, and we find little to no sensitivity of the results to this choice.} Second, it is assumed that the conditional distribution of $\xi$ or $s^{*}_{0}$ given $Z=z$ is non-atomic for almost every $z$. The atomless requirement relates to the admissibility of a randomized imputation rule in the heuristic discussion.

The form of the support functions $h_{\mathcal D(X, \rho)}(u)$ can be explicitly shown using the analytical form in the logit and nested logit models. For reference, the simple and nested logit inequalities that define equation \eqref{eq:identified_set} are described below.

\begin{example}[Simple logit]
\label{ex:simple-logit}
In the simple multinomial logit models, $\varepsilon_{ij}$ shocks have a standard Gumbel distribution and are i.i.d. across $ij$. The market share equations are given by
\begin{align*}
s^{*}_{j} & =\frac{\exp(x'_{j}\beta+\xi_{j})}{1+\sum^{J}_{\ell=1}\exp(x'_{\ell}\beta+\xi_{\ell})}\quad j=1,\dots,J
\end{align*}
The restriction $X\beta+\xi\in\mathcal{D}:=\sigma^{-1}({\cal S})$ reads
\[
\begin{pmatrix}x'_{1}\beta+\xi_{1}\\
\vdots\\
x'_{J}\beta+\xi_{J}
\end{pmatrix}\in\left\{\begin{pmatrix}\log(s_{1}/s^{*}_{0})\\
\vdots\\
\log(s_{J}/s^{*}_{0})
\end{pmatrix}:(s_{1},\dots,s_{J})'\in{\cal S}\right\}.
\]
The true parameter $\beta$ satisfies the moment inequalities
\[
\mathbb{E}\bigg[\sum^{J}_{j=1}u_{j}x'_{j}\beta-\sup_{s\in{\cal S}}\sum^{J}_{j=1}u_{j}(\log s_{j}-\log s^{*}_{0})\biggm| Z\bigg]\leq0\quad\forall u\in\mathbb{R}^{J}\quad\text{a.s.}.
\]
\end{example}

\begin{example}[Nested logit]
\label{ex:nested-logit}
The nested logit is a simple generalization of the multinomial logit model. Let $\gamma_{g}\in(0,1)$ denote the dissimilarity parameter of nest $g$, and let $S_{g}=\sum_{k\in g}s_{k}$ denote its total share. The true parameters $(\beta,\gamma)$ satisfy
\[
\mathbb{E}\bigg[\sum^{J}_{j=1}u_{j}x_{j}'\beta-\sup_{s\in{\cal S}}\sum^{J}_{j=1}u_{j}\bigg(\gamma_{g(j)}\log s_{j}+(1-\gamma_{g(j)})\log S_{g(j)}-\log s^{*}_{0}\bigg)\biggm| Z\bigg]\leq0\quad\forall u\in\mathbb{R}^{J}\quad\text{a.s.}.
\]
\end{example}

\subsection{Bias in share imputation}\label{sec:imputation_bias}
The partial identification setup provides a framework through which to understand and characterize the bias from imputing a share vector $\tilde s$ in the empirical settings we consider where data does not pin down the true share $s^*$. An imputation rule selects $\tilde{s} \in{\cal S}$, for example by assigning shares to ranks through a power law function, by assigning the total share of a group to a representative product, or by replacing the shares reported as zero with a small positive number, and demand is then estimated as if $\tilde{s}$ were the true shares. By inverting the imputed shares, corresponding mean-utilities are imputed $\tilde\delta=\sigma^{-1}(\tilde s;X,\varrho)$. The imputed mean utilities differ from the true ones by the imputation error vector
\begin{equation} \label{eq:imputation-error}
e :=\sigma^{-1}(\tilde s;X,\rho)-\sigma^{-1}(s^{*};X,\rho).
\end{equation}
Attempting to use $\tilde{\delta}$ to point identify the demand parameter via the typical moment conditions yields a psuedo-true parameter $\tilde{\beta}$ that is different from the true $\beta$, easily seen as follows. Assume for simplicity that the nonlinear parameter $\rho$  is known, and $M=K$  so that we are in a just-identified setting, and assume appropriate rank conditions hold, then ${\tilde \beta}$ solves $\mathbb{E}[Z'(\tilde{\delta} - X \tilde{\beta})]=0$, which simplifies to
\[
\tilde \beta=\beta+\underbrace{\mathbb{E}[Z'X]^{-1}\mathbb{E}[Z'e]}_{\text{bias}}. \label{eq:pseud-true-bias}
\]
Thus, the pseudo-true parameter $\tilde{\beta}$ equals the true parameter $\beta$ if and only if the imputation error is orthogonal to the instruments, $\mathbb{E}[Z'e]=0$. Otherwise, the sign and the magnitude of the bias depend on how the imputation error co-varies with the instruments.

The instruments commonly used in the industrial organization literature are of four types. Cost shifters, such as input prices, move prices through marginal costs and are valid when cost shocks are unrelated to demand shocks. Prices of the same product in other markets \citep{hausman1996valuation} move prices through common costs and are valid when demand shocks are independent across markets. Characteristics of rival products, such as their sums over the products of the same firm and of the other firms \citep{BerryLevinsohnPakes1995}, move markups and shares through the degree of competition in the market and are valid when product characteristics are exogenous. Measures of how close each product is to its rivals in characteristics space \citep{gandhi2019measuring} play the same role and are particularly informative about the nonlinear parameters. In each case, validity is a statement about instrument orthogonality with respect to the unobserved demand component $\xi$.

The difficulty for $\mathbb{E}[Z'e]=0$ to hold generically is that relevant instruments are by construction related to product characteristics and shares, but so is the imputation error, as is easily seen from equation~\ref{eq:imputation-error}, since it is the part of the true shares that the imputation rule does not reproduce. Unless imputation is perfect or the imputation rule reproduces every movement in shares that the instruments induce, part of the effect of the instruments on shares remain in the imputation error. Instrument relevance and the validity of the imputation are thus in conflict. We describe below these errors more concretely and how it relates to identification in the three examples discussed in Section~\ref{sec:model}.

In the case of rankings, an imputation that assigns the share $f(r)$ to the product ranked $r$ has imputation error $e_{j}=\log f(r_{j})-\log s^{*}_{j}$ in the simple multinomial logit model. A cost shock that raises the price of product $j$ without changing its rank leaves the imputed share unchanged, so the decline in the true share is absorbed by the imputation error, which is then correlated with cost shifters and Hausman instruments \citep{hausman1996valuation}. Also, the characteristics of rival products change the shares of all products in a market, but the imputed share of the product ranked $r$ may not depend on how close its rivals are, so the instruments of \cite{BerryLevinsohnPakes1995} and \cite{gandhi2019measuring} are correlated with the imputation error as well.

In the case of censoring, dropping the products reported as zero keeps only the products with $s^{*}_{j}\geq\bar s$, which tend to have higher unobserved quality leads to $\mathbb{E}[\xi_{j}\mid Z,s^{*}_{j}\geq\bar s]>0$. In words, since a product is reported as zero when its share is small, censoring may select on $\xi$. Since the instruments shift the probability that a product is reported, rival characteristics, in particular by making the market more crowded, this conditional mean varies with them. Replacing the zeros by a constant $c>0$ instead gives the imputation error $\log c-\log s^{*}_{j}$ for the products reported as zero, which is larger for products whose shares are pushed down by the instruments. Thus, dropping products with small shares or replacing their shares by a small positive number would generate a bias. Instead, the partial identification approach uses information on observed shares and allows for all possible shares for the fringe product below the bound $\bar s$. The identified set of parameters then consists of all parameter values that can generate each of the possible share vectors from observed product characteristics.

In the case of the grouped products, treating each group as a single product with the share being the group total and the characteristics as being the mean or median of the constituent is similar to imputing the group-average share for every product in the group. In this case, the imputation error $e$ is mechanically dependent on observed and unobserved product characteristics, at which point it is obvious that valid instruments generally co-vary with $e$. The data do not reveal how this total is distributed among the products of the group, so the partial identification approach accounts for all possible splits and all implied parameters from each split. Instead, the parameters are informed by how the total share of each group varies across groups and markets, with the characteristics of the products in the group.

Putting imputation in perspective with the partial identification approach, imputation methods select one mean utility vector $\tilde s_t$ in each ${\cal S}$, and may not identify the true parameter when proceeding with the typical point identification approach due to the tension between instrument validity and the resulting bias. In contrast, the partial identification approach in Section~\ref{sec:identif}  treats ${\cal S}$ as data and does not select $\tilde{s}_{t}\in{\cal S}_{t}$ in each market. It requires only that the instruments satisfy $\mathbb{E}[\xi_{t}\mid Z_{t}]=0$ so that all the instruments discussed above remain valid, and it characterizes the parameters consistent with any selection, including the true share $s^*$, which can be viewed as an unattainable imputation rule unless more assumptions are imposed.

\section{Statistical inference for demand parameters}

\label{sec:statistical_inference}
This section discusses how to compute confidence sets for the demand parameters based on the partial identification result. The sharp identified set is defined by conditional moment inequalities
\[
\mathbb{E}\big[u'Xb-h_{\mathcal{D}(X,\varrho)}(u)\;|\; Z \big]\leq0 \quad\forall u\in\mathbb{R}^{J}.
\]
Using non-negative instrument functions $g$, they can be transformed into unconditional moment inequalities
\[
\mathbb{E}\big[g(Z)\{u'Xb-h_{\mathcal{D}(X,\varrho)}(u)\}\big]\leq0
\quad\forall u\in\mathbb{R}^{J}, \; \forall g:\mathbb{R}^{J\times M} \to \mathbb{R}_+^J.
\]
Furthermore, by absorbing the directions $u$ into the scalar instrument function $g(Z)$ and because support functions are positively homogeneous, we can write the inequalities in terms of direction functions $v:\mathbb{R}^{J\times M} \to \mathbb{R}^J$
\begin{align}
\mathbb{E}\big[v(Z)'Xb
-h_{\mathcal{D}(X,\varrho)}\big(v(Z)\big)\big]\leq0
\quad\forall v:\mathbb{R}^{J\times M} \to \mathbb{R}^J
\label{eq:mom_ineq_u}
\end{align}
This is an uncountable collection of moment inequalities, one inequality for each choice of direction function. For feasible computation and following the standard approach in the literature (cf. \citealp{andrews2017many,armstrong2016multiscale}), we use a finite collection of directional functions ${\cal V}_{T}$ that expands with $T$. There are two intuitive reasons for this. One reason is to ensure that all moment restrictions in \ref{eq:mom_ineq_u} are utilized in the large sample limit if ${\cal V}_{T}$ is a sufficiently rich sieve that expands appropriately as $T$ increases. Another reason is that with a larger sample size $T$ one could afford to utilize more of the inequalities in \ref{eq:mom_ineq_u} without losing finite-sample power. Choices of $\mathcal{V}_T$ we found to work well in simulations are discussed in the simulations section.

Given a sample of $T$ markets and a collection of directional functions ${\cal V}_{T}$, the confidence set $\mathrm{CS}_{T}$ is then computed based on tests of the following null hypotheses over candidates $\vartheta:=(b,\varrho)$:
\[
H_{0}(\vartheta):\quad\mathbb{E}\big[v(Z)'Xb
-h_{\mathcal{D}(X,\varrho)}\big(v(Z)\big)\big]\leq0
\quad\text{ for all }v\in\mathcal{V}_{T}.
\]
We apply \citet{chernozhukov2018many} to test these hypotheses, utilizing the max studentized statistics
\begin{align*}
\Lambda_{T}(\vartheta) & :=\max_{v\in\mathcal{V}_{T}}\sqrt{T}
\widehat{\mu}_{v}(\vartheta)
\big/\widehat{\sigma}_{v}(\vartheta),
\end{align*}
where
\begin{align*}
\widehat{\mu}_{v}(\vartheta) & :=\frac{1}{T}\sum^{T}_{t=1}
\bigg(v(Z_{t})'X_{t}b
-h_{\mathcal{D}(X_{t},\varrho)}\big(v(Z_{t})\big)
\bigg)\\
\widehat{\sigma}_v(\vartheta) & :=\sqrt{\frac{1}{T}\sum^{T}_{t=1}
\bigg(v(Z_{t})'X_{t}b
-h_{\mathcal{D}(X_{t},\varrho)}\big(v(Z_{t})\big)
-\widehat{\mu}_{v}(\vartheta)\bigg)^{2}}.
\end{align*}
The test rejects $H_{0}(\vartheta)$ when $\Lambda_{T}(\vartheta)>c_{\alpha}$ for critical values $c_{\alpha}$ calculated using the bootstrap methods in \citet{chernozhukov2018many}. The resulting confidence set consists of values of $\vartheta$ not rejected, $\mathrm{CS}_{T}:=\{\vartheta:\Lambda_{T}(\vartheta)\leq c_{\alpha}\}$.

\subsection{The choice of direction functions ${\cal V}_{T}$}

Operationalizing the inference procedure involves choosing the set of direction functions ${\cal V}_{T}$. In principle, ${\cal V}_{T}$ can contain any function from $\mathbb{R}^{J\times M} \to \mathbb{R}^J$, and the theoretical validity of \citet{chernozhukov2018many}'s tests permits the number of functions $|{\cal V}_{T}|$ to be exponential in $T$. Despite this freedom, we have found in our simulations that certain choices of $\mathcal{V}_T$ led to better finite-sample performance. The subsection discusses some default options that appears to work well for the typical sample sizes in applications.

When no shares are observed, we recommend functions $v(Z_t)$ related to the span of the instrument matrix $Z_{t}$, i.e., $Z_{t}w$ for $w\in\mathbb{R}^{M}$. This choice can be motivated by inspecting the conditional moment restriction in the sharp identified set in ~\ref{eq:sharp_set} , wherein $b$ lies in the set when
${\mathbb E}[\sigma^{-1}(s;X,\varrho)-Xb \;|\; Z] = 0$ for some $s$ such that $ P(s \in {\cal S}) = 1$. The conditional moment restriction implies the orthogonality condition $\mathbb{E}[Z'Xb ] = {\mathbb E}[Z' \sigma^{-1}(s;X,\varrho)]$. By the supporting hyperplane projection argument as in Section~\ref{sec:identif}, it follows that
\[
 \mathbb{E}[(Zw)'Xb ]  = {\mathbb E}[(Zw)' \sigma^{-1}(s;X,\varrho)] \leq h_{\mathcal D(X,\varrho)} (Zw), \forall w \in \mathbb{R}^M.
\]Thus, the directions $Zw$ can be viewed as directions that utilize information in the linear orthogonality conditions implied by the conditional mean restriction. Taking other basis function transformations of columns of $Z$, denoted by the matrix $\Psi_Z$, and considering the directions in its span is also reasonable, using analogous arguments applied to $\mathbb{E}[\Psi_Z'Xb ] = {\mathbb E}[\Psi_Z' \sigma^{-1}(s;X,\varrho)]$.

In addition to using $Z_{t}w$ as directional functions, we make several transformations to it, including taking the positive part $(Z_{t}w)_{+} := (\max\{Z'_{jt} w, 0\}:j=1,...,J)$ and masking it based on the value of norms $\| Z_t w \|$ or $\| (Z_t w)_+ \|$. To be specific, we consider the collection
\begin{align*}
\mathcal{V}_T &:=\big\{v_{w,B},\;v^+_{w,B}:
w\in{\cal W}_{T},\,B\in{\cal B}_{T}\big\},\\
&\text{where}\quad\left\{\begin{aligned}
v_{w,B}(Z) &:= Z w\;\mathds{1}\{\|Z w\|_2\in B\},\\
v^+_{w,B}(Z) &:= (Z w)_+\;\mathds{1}\{\|(Z w)_+\|_2\in B\}.
\end{aligned}\right.
\end{align*}
Here ${\cal W}_{T}\subset\mathbb{R}^{M}$, and the masking sets $\mathcal{B}_T$ are partitions of $\mathbb{R}_+$ that grow finer as $T$ increases. We suggest setting the default number of vectors in ${\cal W}_{T}$ to $M\sqrt{T}$ and choosing sets in ${\cal B}_{T}$ to contain roughly 10-20 markets each, following similar recommendations made in \cite{andrews2017many}.

When some market shares of the same product are observed across markets, as is common in applied settings, we propose to choose $v$ that focuses on product characteristics of the observed products, since heuristically these directions will tend to be most aligned with utility directions of observed products, where the set $\cal D$  is most informative. Let $O\in\mathbb{R}^{J\times J}$ be the fixed diagonal matrix with 1 on the observed indices and 0 otherwise.\footnote{If the observed products $M$ are random across markets, the directions depend on $(Z,O)$ and remain valid under random censoring in the sense that $\mathbb{E}[\xi\mid Z,O]=0$.} We consider
\begin{align*}
\mathcal{V}_T &:=\big\{v_{w,B},\;v^+_{w,B}:
w\in{\cal W}_{T},\,
B\in{\cal B}_{T}\big\},\\
&\text{where}\quad\left\{\begin{aligned}
v_{w,B}(Z) &:= OZ w\;\mathds{1}\{\|OZ w\|_2\in B\},\\
v^+_{w,B}(Z) &:= (OZ w)_+\;\mathds{1}\{\|(OZ w)_+\|_2\in B\}.
\end{aligned}\right.
\end{align*}

\section{Computation of support functions}

\label{sec:computational_characterization}
At the inference stage, computing the test statistics requires computing the support function $h_{{\cal D}_{t}}(u)=\sup_{d\in\mathcal{D}_{t}}u'd$ for the feasible utility set of each market ${\cal D}_{t}$ for many directions $u$. Since ${\cal D}_{t}$'s are complicated, non-convex sets, its support function values $h_{{\cal D}}(u)$ may be non-trivial and costly to compute, especially if the dimension of ${\cal D}$ is large.

Since the support function of ${\cal D}$  is equal to the support function of $\overline{\rm co} {\cal D}$, i.e., $h_{\mathcal{D}}(u)=h_{\overline{{\rm co}}\mathcal{D}}(u)$, and the objective function for the support function optimization problem is linear, the problem $\sup_{d \in \overline{\rm co} {\cal D}} u'd$ is always convex. The difficulty in computation is therefore related to whether there is a tractable representation of $\overline{\rm co} {\cal D}$  such that we can obtain values of $h_{{\cal D}}(u)$ in an efficient and reliable manner, at least for directions $u$  we care about for inference, described in the previous section.

Accordingly, we divide the discussion into two cases: (i) where we can exactly describe $\overline{\rm co} {\cal D}$ in a standard constraint form; (ii) when it is not obvious how to do so, in which case we propose to approximate $\overline{\rm co} {\cal D}$ by sampling points on ${\cal D}$. Specifically, for the multinomial logit and under certain constraint such as rankings, bounded, or censored shares, we provide an exact characterization of the support function value that can be obtained by convex optimization. For other cases, we propose to obtain an approximation of the support functions by sampling points on ${\cal D}$ via demand inversion. The sampling can be done adaptively to best approximate support functions evaluated at directions that are relevant for inference.

\subsection{Exact characterizations of support functions}

The support functions $h_{\mathcal{D}}(u)=\sup_{d\in\mathcal{D}}u'd$ can be computed exactly by the convex optimization problem \eqref{eq:logit-support-fn-opt} in the simple logit model in the case of rankings with a combination of observed, bounded, and censored shares as the induced  $\overline{{\rm co}}\mathcal{D}$ admits a simple characterization. We prove in Appendix \ref{app:computational_characterization} that in these cases $\mathcal{D}$ decomposes as a total inside-share restriction $\{d:\log(1 + \sum_{j=1}^J \exp(d_j)) = -\log s^{*}_{0}\} $, and a polyhedral restriction characterized by linear inequalities, which implies  $\overline{{\rm co}}\mathcal{D}$ can be written as the intersection of two convex sets. The first is the total-inside share restriction above; the second is the convex hull of a finite set $\cal Y$ of points characterized in more detail in Appendix~\ref{app:computational_characterization}.

This implies that for any given $\mathcal{D}$ and direction $u$, the support function $h_{\mathcal{D}}(u)$ can be evaluated by solving the following standard-form convex optimization problem
\begin{align}
\max_{d,\alpha}\: & u'd\nonumber \\
\text{subject to } & \log \bigg(1 + \sum_{j=1}^J \exp(d_j)\bigg)\leq-\log s^{*}_{0},\label{eq:logit-support-fn-opt}\\
 & d=\sum_{y\in\mathcal{Y}}\alpha_{y}y,\quad
 \alpha_y \geq0 \;\forall y\in\mathcal{Y},\quad
 \sum_{y \in \mathcal{Y}} \alpha_{y}=1,\nonumber
\end{align}
where we introduced auxiliary variables $\alpha_1, ..., \alpha_{| {\cal Y}|}$ to restrict the choice of $d$  inside the convex hull of $\cal Y$.

Under general linear constraints, when this characterization does not apply, the support function can also be written as a convex optimization problem for multinomial and nested logit, but only when directions $u \geq 0$ lies on the positive orthant. This is easily seen via the concave demand inversion formulas of multinomial logit and nested logit described in Examples~\ref{ex:simple-logit} and~\ref{ex:nested-logit}.

\subsection{Approximations of support functions}

When support function values are not easily characterized such as in the nested logit, random coefficient logit or probit models, it is possible in principle to resort to general nonlinear optimization. We find instead that a more efficient approach to pursue is an approximation of the support function based on sampling points on ${\cal S}$. In our setting, each ${\cal S}_t$ is a polyhedron, and its vertices are simple to compute from the linear inequalities that describe them. Faces and interior points of $\mathcal{S}_t$ can then both be easily sampled through various convex combinations of the vertices.

Given a sample of points $\underline{\cal S}_t\subset{\cal S}_t$, we compute its corresponding points in $\underline{\cal D}_t(X_t, \rho)$ via demand inversion: $\underline{\cal D}_t(X_t, \rho) = \{\delta \in \mathbb R^J : \exists s \in \underline{\cal S}_t, \delta = \sigma^{-1}(s; X_t, \rho) \}$. By construction, it follows that $\underline{\cal D}_t \subset \mathcal D_t$, and that the approximation gets progressively accurate as the number of sampled points grows, implying also that our approximation of the supporting function values becomes increasingly accurate. Having obtained a sample of points $\underline{\cal D}_t\subset{\cal D}_t$, the support function is approximated by $\max_{d\in\underline{\cal D}_t}u'd$. Relating to the logit case where we exactly characterize $\overline{\rm co} {\cal D}_t$, here we instead effectively approximate $\overline{\rm co} {\cal D}_t$ by an inner polyhedral approximation $\overline{\rm co} {\underline{\cal D}}_t$.

Since the directions needed for inference $v(Z_t)$ are known for each market $t$, we can adapt sampling to these directions and make market-specific sets of sampled points so that the approximations are best at points relevant for inference. For each market, we first invert demand at vertices and a subset of fixed sampled points on faces and in the interior of ${\cal S}_t$. For each $v(Z_t)$, we take the sampled point $s$ with the largest $v(Z_t)'\sigma^{-1}(s;X_t,\varrho)$ and use its gradient at $s$ to maximize a linear approximation of this objective over ${\cal S}_t$. Then, convex combinations of $s$ and this linear maximizer are added to the shared pool of sampled points.

\section{Simulations}

\label{sec:simulations} We conduct two sets of Monte Carlo simulations for demand estimation with sales ranking data to assess finite-sample coverage of the inference procedure proposed. In the first set of simulations, we assess coverage of the true parameter and reduction of confidence sets when more shares become observed in a simple logit setting with no endogeneity. In the second set of simulations, we assess how the moment inequality inference procedure proposed performs in a BLP model with endogenous prices and heterogeneous taste for price. We compare coverage of our procedure with an imputation-then-estimate procedure based on \citet{chevalier2003measuring}. In both sets of experiments, we find that our method attains coverage of the true parameter at the nominal level, and that inference becomes more powerful as more shares are observed. In contrast, the imputation-based procedure commonly used in practice suffers from substantial bias across simulations.

\subsection{Coverage in the simple logit model}

We use a correlated Gaussian design containing two simulated product characteristics calibrated from Dominick's beer data to capture differences across products and dependence within a market.\footnote{We select the \(50\) beer products with prices recorded most frequently and retain the \(187\) store-weeks in which all \(50\) products have positive recorded prices.
We take logs of package volume and price per package and standardize each variable using its mean and standard deviation across the selected product-market observations.
Let $a_j$ be the standardized log package volume of product $j$, $b_j$ its mean standardized log package price, and $R$ the correlation matrix of log package prices across products.
The simulated characteristics are generated as $x_{jt}=(a_j,b_j+e_{jt})'$, where $(e_{1t},\ldots,e_{Jt})'\sim N_J(0,R)$.
Each innovation \(e_{jt}\) has variance one, with cross-product correlations given by \(R\).
Data are provided by the James M. Kilts Center at the University of Chicago Booth School of Business and downloaded from \url{https://www.chicagobooth.edu/research/kilts/research-data/dominicks}.}
We simulate unobserved demand characteristics $\xi_{j}\overset{\mathrm{iid}}{\sim}N(0,0.5)$ independently of $X$, so we set $Z=X$ as instruments.
Markets are then sampled independently.
Market shares are calculated based on the simple logit model for the first set of simulations.
The directional functions used for inference used $ 2\sqrt{T}$ equally spaced random vectors in $\mathbb R^2$ as base directions, giving $15$, $20$, and $29$ base directions for $T=50,100,200$, respectively.

\begin{figure}[htbp]
\centering
\includegraphics[width=0.90\textwidth]{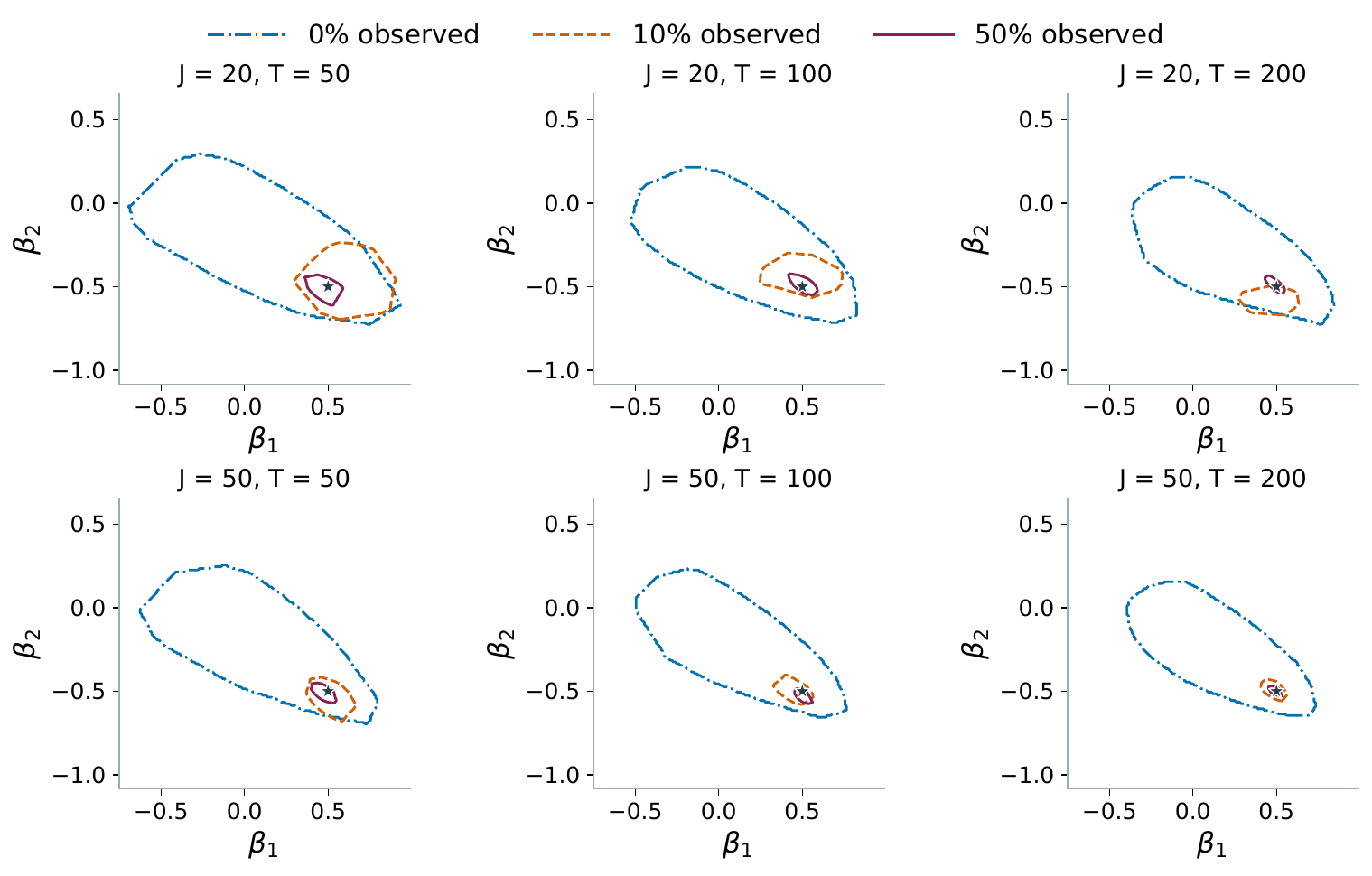}
\caption{Simple-logit confidence sets}
\label{fig:coverage}
\begin{minipage}{0.9\textwidth}
{\footnotesize\textit{Note:} Curves represent the median set by area.
Blue dash-dotted, orange dashed, and purple solid denote $0\%$, $10\%$, and $50\%$ observed shares.
Stars mark the true $\beta=(0.5,-0.5)'$.}
\end{minipage}
\end{figure}

Table \ref{tab:mc-coverage} shows how, across simulations varying the number of products and the number of markets, coverage improves as the number of exactly-observed shares increases. While the confidence sets with no exact market shares is large, the moment inequalities approach still attains correct coverage and utilizes the identifying information contained in the ranking data. With observed inside shares, coverage of our procedure ranges from $91/100$ to $100/100$ and for most sampling designs attains the nominal level of 95\%. Exact shares substantially reduce the area of the confidence set, indicating tighter identification. This reduction in area can be easily seen from Figure~\ref{fig:coverage}, which overlays boundaries of a confidence set from the $0\%$, $10\%$, and $50\%$ observed-share designs at all six $(J,T)$ combinations, where we show the median confidence set across all simulations, ordered by the size of the confidence area.

\subsection{Comparison with imputation in random-coefficient logit models}

In the second set of simulations, we consider a BLP-style random-coefficient logit model with $J=50$ products and $T=100$ markets.
Utility is
\[
 u_{ijt}=\beta x_{jt}+\alpha_i p_{jt}+\xi_{jt}+\varepsilon_{ijt},
 \qquad \alpha_i=\mu_\alpha+\sigma_\alpha\nu_i,
 \qquad \nu_i\sim N(0,1),
\]
where $x_{jt}$ is a nonprice characteristic, $p_{jt}$ is price, and $\varepsilon_{ijt}$ is an independent standard Type-1 extreme-value shock.
The outside good has utility $\varepsilon_{i0t}$.
We set $(\beta,\mu_\alpha,\sigma_\alpha)=(0.5,-3,0.5)$ as the true parameter.
The nonprice coefficient is homogeneous, and only the price coefficient varies across consumers.
All three parameters are estimated.

We generate the nonprice characteristic and marginal costs using the calibrated values $a_j$ and $b_j$:
\[
 \begin{split}
 x_{jt}&=a_j+0.35e^x_{jt},\\
 mc_{jt}&=0.5\exp\{0.10+0.15b_j+0.25x_{jt}+0.35e^c_{jt}+0.10\omega_{jt}\},
 \end{split}
\]
where $e^x_{jt}$, $e^c_{jt}$, and $\omega_{jt}$ are independent standard normals.
Unobserved demand characteristics are $\xi_{jt}\overset{\mathrm{iid}}{\sim}N(0,0.5)$, independently of these shocks and consumer tastes.
Successive blocks of four product labels belong to the same firm.

For each market, we solve for prices using the multi-product Bertrand first-order condition for prices.
\[
 s_{jt}(p_t)+\sum_{\ell:f(\ell)=f(j)}
 (p_{\ell t}-mc_{\ell t})\frac{\partial s_{\ell t}(p_t)}{\partial p_{jt}}=0,
 \qquad j=1,\ldots,J,
\]
where $f(j)$ denotes the owner of product $j$.
\footnote{We check positive markups and the firm's local second-order conditions at the computed prices.}
Prices are endogenous and depend on unobserved quality through the differentiated Bertrand pricing rule above. While the proposed method can be extended to partially identify supply parameters such as marginal costs, this is out of the scope of this example.

Given prices, mean utilities are $\delta_{jt}^{*}=\beta x_{jt}+\mu_\alpha p_{jt}+\xi_{jt}$, and inside shares are
\[
 s_{jt}^{*}=\int
 \frac{\exp\{\delta_{jt}^{*}+\sigma_\alpha p_{jt}\nu\}}
 {1+\sum_{\ell=1}^{J}\exp\{\delta_{\ell t}^{*}+\sigma_\alpha p_{\ell t}\nu\}}
 \,d\Phi(\nu).
\]
Replacing the numerator by one gives the outside share.
Shares are choice probabilities, without sampling noise.

We observe the outside share and complete inside-share ranking in each market, together with exact shares for $m\in\{15,35\}$ products.
The observed products are the first $m$ fixed labels, held fixed across markets, so that the $15$-product set is contained in the $35$-product set.

In the main specification, marginal costs are observed.
The instruments include a constant, the nonprice characteristic, marginal cost, and quadratic differentiation instruments constructed from nonprice characteristics and marginal costs of other products of the same firm and rival firms.
Both estimation procedures use the same instruments.
Appendix~\ref{app:simulation_instruments} gives the exact construction and reports comparisons using BLP and Gandhi--Houde instruments when marginal costs are not observed.

We compare our procedure with the prevalent approach in the literature of using a parametric inversion to impute market shares before proceeding with estimating demand.
Parametric inversion uses all $m\times T$ observed shares across markets to estimate a power law relationship in the spirit of \citet{chevalier2003measuring} (CG):
\[
 \log(s_{jt}^{*})=\kappa+\eta\log(r_{jt})+e_{jt},\qquad j\in\mathcal J_o,
\]
where $\mathcal J_o$ denotes the observed products, and $r_{jt}$ is the sales rank.
Observed shares are kept unchanged.
For each candidate $\sigma_\alpha$, BLP demand inversion recovers mean utilities $\hat\delta_t(\sigma_\alpha)$ from imputed and observed shares.
We estimate $(\beta,\mu_\alpha,\sigma_\alpha)$ jointly by one-step GMM, minimizing $\hat g'W\hat g$, where
\[
 \hat g=\frac{1}{T}\sum_t Z_t'
 \big(\hat\delta_t(\sigma_\alpha)-\beta x_t-\mu_\alpha p_t\big),
 \qquad W=\left(\frac{1}{T}\sum_t Z_t'Z_t\right)^{-1}.
\]
While it would be possible to simply compute confidence intervals in the GMM procedure, that would not account for uncertainty in the parametric inversion. To take into account the uncertainty in the CG procedure, we calculate standard errors by bootstrapping markets and estimating a new power law in each bootstrap draw.
We then refit the power law and re-estimate all three demand parameters in each draw.

The moment inequalities procedure instead uses all share vectors consistent with the ranking, observed inside shares, and outside share to bound the feasible mean utilities at each candidate dispersion.
Confidence sets are obtained using the CCK moment-inequality test over a joint grid in $(\beta,\mu_\alpha,\sigma_\alpha)$ at nominal level $95\%$.
The displayed parameter pairs are projections of this joint set, with the third parameter projected out.
Appendix~\ref{app:simulation_implementation} gives the direction functions, numerical grids, and support-function approximation.

\begin{figure}[htbp]
    \centering
    \begin{subfigure}[b]{\textwidth}
        \centering
        \includegraphics[width=\textwidth]{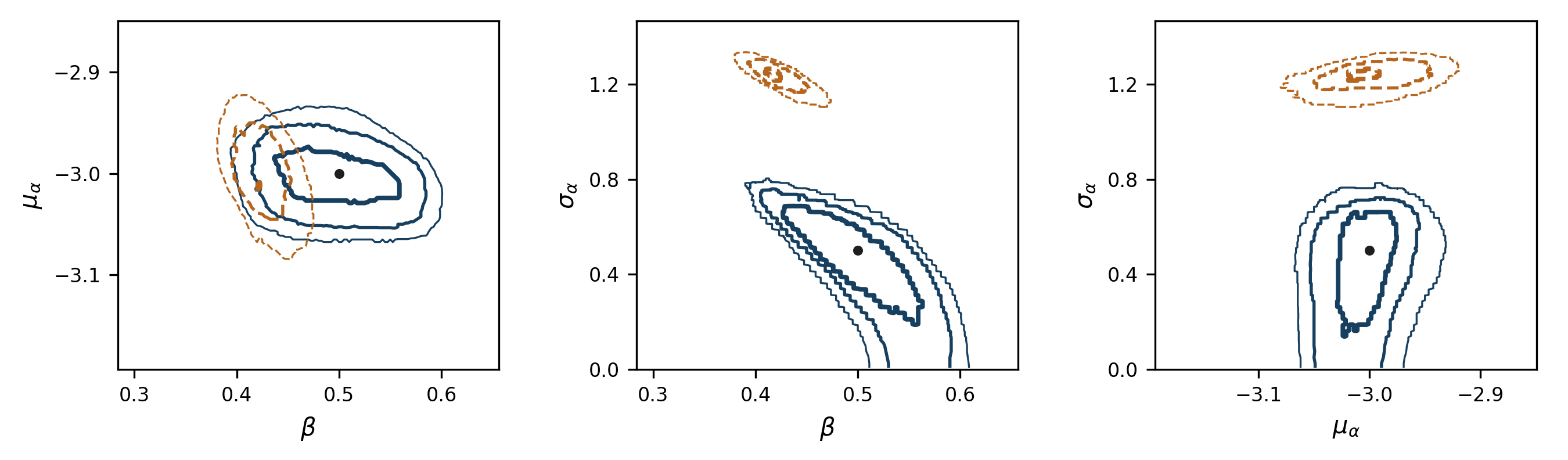}
        \caption{15/50 Observed Shares}
        \label{fig:coverage_a}
    \end{subfigure}
    \vfill
    \begin{subfigure}[b]{\textwidth}
        \centering
        \includegraphics[width=\textwidth]{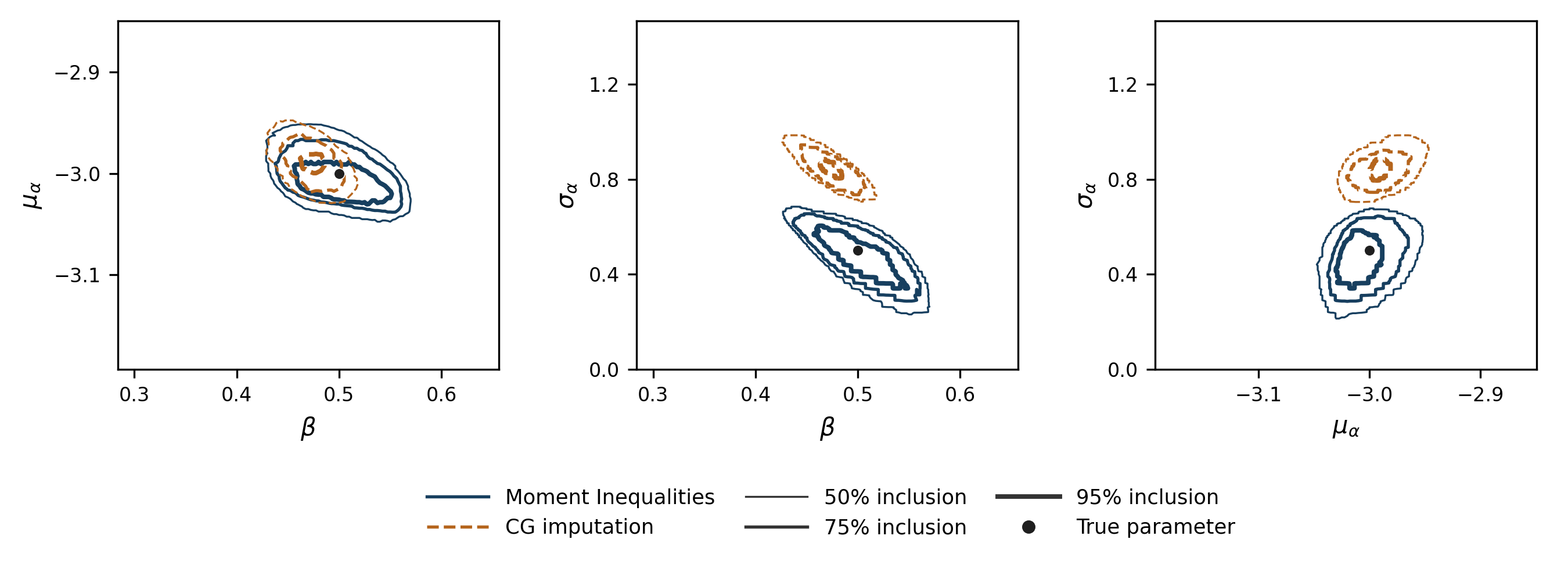}
        \caption{35/50 Observed Shares}
        \label{fig:coverage_b}
    \end{subfigure}
    \caption{Coverage Across Simulations}
    \label{fig:cg-coverage}
    \begin{minipage}{0.9\textwidth}
        \footnotesize
        \textit{Note:} The figure shows the three parameter pairs $(\beta,\mu_\alpha)$, $(\beta,\sigma_\alpha)$, and $(\mu_\alpha,\sigma_\alpha)$ for CG imputation and Moment Inequalities, using observed-cost instruments.
        Each pair projects out the third parameter from a nominal $95\%$ joint confidence set.
        Thin, medium, and thick curves bound regions with at least $50\%$, $75\%$, and $95\%$ inclusion across $52$ replications, not different confidence levels.
        Each replication has $50$ products and $100$ markets.
        Filled dots mark the true parameter pairs.
        The upper panel has $15/50$ observed inside shares, and the lower panel has $35/50$; the remaining shares are restricted by the ranking and add-up condition.
    \end{minipage}
\end{figure}

Figure~\ref{fig:cg-coverage} compares the two procedures using observed-cost instruments and the same $52$ replications across share counts and instrument specifications.
For each parameter pair, the curves cover values included in at least $50\%$, $75\%$, or $95\%$ of the projected confidence sets.
Table~\ref{tab:blp_iv_parameter_summary} reports average projected lengths, parameterwise coverage, and imputation bias for all three instrument specifications.
With observed-cost instruments, the moment-inequality confidence set for price-taste dispersion contains the true value $\sigma_\alpha=0.5$ in all $52$ replications at both share counts, while the CG projection misses it in every replication. The linear parameters are also correctly estimated in our procedure, while CG often fails to include the true parameter in the 95\% confidence interval.
Observing $35$ rather than $15$ of the $50$ inside shares reduces the average length of our projection by about one-third throughout the simulations. The trade-off is that the moment-inequality confidence set, while still being precise, is up to 6-times as large as the CG imputation confidence interval. As the number of observed shares increases, the relative size of the moment-inequality confidence set with respect to the CG imputation decreases significantly, being only about twice as large in most of the 35 observed-shares simulations.

\section{Conclusion}
This paper proposes a novel method based on partial identification to estimate demand parameters when market shares are unobserved, and the only available sales data restrict the true market shares by linear inequalities.
Prominent examples include rankings of products, grouped market shares, and censored shares for fringe products. The identification arguments are an extension of the interval regression approach of \cite{ManskiTamer2002} to a case where moment inequalities are determined by structural non-linear inversion of the incomplete data. The sharp identified set can be described by moment inequalities following the support function approach of \cite{BMM2011}. Confidence sets for demand parameters can be computed efficiently and result in meaningful bounds in our Monte Carlo simulations. In simulations, we show that commonly used methods that restore point identification by imposing additional restrictions on unobserved sales data can be biased. In comparison, our confidence sets include the truth systematically and become tighter as the number of observed shares increases.

\bibliography{references}

\newpage
\appendix
\numberwithin{thm}{section}
\numberwithin{table}{section}
\numberwithin{figure}{section}

\section{Sharpness of the identified set with random set theory}

\label{sec:sharpness}

\subsection{Preliminaries}

We list some basic definitions used in our identification analysis. See \citet{molchanov2018random} for a complete treatment.

Fix a probability space $(\Omega,\mathcal{F},P)$. The expectation $\mathbb{E}$ for random variables in $\mathbb{R}^{d}$ denotes integration with respect to $P$.

\begin{defn}[Random closed set] A set-valued map $\mathcal{X}:\Omega\rightrightarrows\mathbb{R}^{d}$ is a \emph{random closed set} if $\mathcal{X}(\omega)$ is closed for almost every $\omega\in\Omega$ and, for every compact $\mathcal{K}\subseteq\mathbb{R}^{d}$,
\[
\{\omega\in\Omega:\mathcal{X}(\omega)\cap\mathcal{K}\neq\varnothing\}\in\mathcal{F}.
\]
\end{defn}

\begin{defn}[Hausdorff norm]
For a nonempty closed set $\mathcal{A}\subset\mathbb{R}^{d}$, its \emph{Hausdorff norm} is
\[
\|\mathcal{A}\|_{H}:=\sup_{a\in\mathcal{A}}\|a\|_{2},
\]
where $\|\cdot\|_{2}$ denotes the Euclidean norm.
\end{defn}

\begin{defn}[Measurable selection] A random vector $X:\Omega\to\mathbb{R}^{d}$ is a \emph{measurable selection} of $\mathcal{X}$ if it is $\mathcal{F}/\mathcal{B}(\mathbb{R}^{d})$-measurable and
\[
X(\omega)\in\mathcal{X}(\omega)\qquad\text{almost surely}.
\]
Denote
\[
\operatorname{Sel}\mathcal{X}:=\{X:X\text{ is a measurable selection of }\mathcal{X}\}.
\]
\end{defn}

\begin{defn}[Aumann expectation] The \emph{Aumann expectation} of $\mathcal{X}$ is
\[
\mathbb{E}\big[\mathcal{X}\big]:=\operatorname{cl}\left\{ \mathbb{E}\big[X\big]:X\in\operatorname{Sel}\mathcal{X}\text{ and }\mathbb{E}\big[|X|\big]<\infty\right\} .
\]

\end{defn}

\subsection{Formal model and identification analysis}

We present the formal model for our partial identification result below. For generality and ease of notation, note that we assume the observable directly consists of a random set $\mathcal{S}$. In Section \ref{sec:model}, we have discussed how different cases of coarse sales data directly map to $\mathcal{S}$.

\begin{assumption}[Probability Model]\label{ass:model} Let $(\Omega,{\cal F},P)$ be a probability space on which all random elements below are defined.
The observables consist of $(s^{*}_{0},X,Z,{\cal S})$ where $s^{*}_{0}$ is a random variable in $(0,1)$, $X$ a random matrix in $\mathbb{R}^{J\times K}$, $Z$ is a random matrix in $\mathbb{R}^{J\times M}$ with $K \leq M$, and ${\cal S}$ is a random closed set in $\Delta^{J}$. The latent variables consist of $(\xi,s^{*})$ where $\xi$ is a random vector in $\mathbb{R}^{J}$ and $s^{*}$ is a random vector in $\Delta^{J}$.

Assume that the following conditions hold: \\
(i) $P(\mathcal{S} \subset \Delta^{J}_{\epsilon}(s_0^{*})) = 1$ where
\[\Delta^{J}_{\epsilon}(s_0^{*}):=\bigg\{s \in \Delta^{J}: s_0^* + \sum_{j=1}^{J} s_j = 1 \text{ and } s_{j}\geq\epsilon\ \,\forall j\in[J]\bigg\}\]
and $P(\epsilon \leq s_0^{*} \leq 1-\epsilon)=1$ for some $\epsilon>0$. Also, $P(X \in \mathcal{K}) = 1$ for some compact $\mathcal{K} \subset \mathbb{R}^{J \times K}$.

(ii) ${\cal F}=\Sigma(s^{*}_{0},X,Z,{\cal S},\xi,s^{*})$ and $(\Omega,{\cal F},P)$ has no $\Sigma(Z)$-atoms\footnote{$\Sigma(Z)$ denotes the sigma algebra generated by $Z$.}: If $P(\mathcal{A})>0$, then there exists $\mathcal{B}\subset\mathcal{A}$ such that $0<P(\mathcal{B}\mid Z)<P(\mathcal{A}\mid Z)$ with positive probability.

(iii) The observables and latent variables satisfy
\begin{align*}
\mathbb{E}\big[\xi\bigm| Z\big] & =0,\\
\sigma(X\beta+\xi\,;\:X,\rho) & =s^{*},\\
P(s^{*}\in{\cal S}) & =1.
\end{align*}
for some $\beta\in\mathbb{R}^{K},\rho\in\mathbb{R}^{L}$. Assume that the demand map is a function $\sigma:\mathbb{R}^{J}\times\mathbb{R}^{J\times K}\times\mathbb{R}^{L}\to{\rm int}\Delta^{J}$, where $\sigma(\cdot\,;\,\cdot,\varrho)$ is a homeomorphism for every $\varrho$.
\end{assumption}

\begin{rem} (1) ${\cal S}$ is the random set of feasible share vectors in $\Delta^{J}$ that obey the observed coarse sales data described in Section \ref{sec:model} and moreover are lower-bounded coordinate-wise by some minimum market share $\epsilon>0$ that can be taken as an arbitrarily small positive number.
Without such a bound, the set $\mathcal{S}$ includes market share vectors with some coordinate equal to zero, which in standard models means the corresponding products yield negative infinity utility. We explicitly rule out such degeneracy. The boundedness assumptions on $X$ we make in (i) serve to simplify the technical arguments, but can be relaxed with a more detailed analysis.

(2) Either ${\cal L}(\xi\mid Z)$ or ${\cal L}(s^{*}_{0}\mid Z)$ being non-atomic almost surely is sufficient for $(\Omega,{\cal F},P)$ to have no $\Sigma(Z)$-atoms.\footnote{${\cal L}(Y\mid Z)$ denotes the conditional distribution of $Y$ given $Z$.}
\end{rem}

\begin{defn}[Sharp identified set] In the context of Assumption \ref{ass:model}, define the sharp identified set as
\[
\Theta_{\mathrm{sharp}}:=\bigg\{(b,\varrho)\in\mathbb{R}^{K+L}:\exists\delta\in{\rm Sel}(\sigma^{-1}({\cal S}\,;\,X,\varrho))\text{ such that }\mathbb{E}\big[\delta-Xb\bigm| Z\big]=0\bigg\}.
\]
\end{defn}

\begin{rem} The sharp identified set can also be written as
\[
\bigg\{(b,\varrho)\in\mathbb{R}^{K+L}:0\in\mathbb{E}\big[\sigma^{-1}({\cal S}\,;\,X,\varrho)-Xb\bigm| Z\big]\bigg\}
\]
where $\mathbb{E}\big[{\cal A}\bigm| Z\big]$ is the conditional Aumann expectation of random closed set ${\cal A}$. This expression makes clear the parallel to the point identification moment condition $\mathbb{E}\big[\sigma^{-1}(s^{*};X,\rho)-X\beta\bigm| Z\big]=0$. The interpretation of the sharp identification set is the set of parameter values $b,\varrho$ such that there is some latent unobserved characteristic vector $\tilde{\xi}$ such that $\mathbb{E}\big[\tilde{\xi}\bigm| Z\big]=0$ and the resulting utility vector $\delta=Xb+\tilde{\xi}$ is almost surely in $\sigma^{-1}({\cal S};X,\varrho)$. That is, $b,\varrho,\tilde{\xi}$ generate the same market share ranking distribution as $\beta,\rho,\xi$ from the true data generating process, i.e., they are observationally equivalent.
\end{rem}

\begin{thm} Under Assumption \ref{ass:model}, it holds that
\begin{align*}
\Theta_{\mathrm{sharp}} & =\bigg\{(b,\varrho)\in\mathbb{R}^{K+L}:-\mathbb{E}\bigg[\sup_{d\in\sigma^{-1}({\cal S};X,\varrho)}u'(d-Xb)\bigm| Z\bigg]\leq0\quad\forall u\in\mathbb{R}^{J}\,\text{a.s.}\bigg\}\\
 & =\bigg\{(b,\varrho)\in\mathbb{R}^{K+L}:u'\mathbb{E}[X\mid Z]b\leq\mathbb{E}\bigg[\sup_{d\in\sigma^{-1}({\cal S};X,\varrho)}u'd\bigm| Z\bigg]\quad\forall u\in\mathbb{R}^{J}\,\text{a.s.}\bigg\}
\end{align*}
\end{thm}

\begin{proof} The second equality is obvious.
For the first equality, we apply Theorem 2.1 of \cite{BMM2011}. The hypotheses of that theorem (Assumptions 2.1 through 2.5 in \cite{BMM2011}) are verified in our setting as follows.

\cite{BMM2011}-Assumption 2.1 is directly verified by the setup of Assumption \ref{ass:model} and condition (ii).

\cite{BMM2011}-Assumption 2.2: Define
\[
{\cal Q}_{b,\varrho}({\cal S},X)=\sigma^{-1}({\cal S};X,\varrho)-Xb.
\]
Clearly, for each $b,\varrho$, we have that ${\cal Q}_{b,\varrho}$ is a set-valued map.

\cite{BMM2011}-Assumption 2.3: We verify that ${\cal Q}_{b,\varrho}({\cal S},X)$ is an absolutely integrable random closed set for every $b,\varrho$ under our assumptions. By Assumption \ref{ass:model}(iii), ${\cal Q}_{b,\varrho}({\cal S},X)$ is the image of a continuous map applied to the random closed set ${\cal S}\times\{X\}$; thus, ${\cal Q}_{b,\varrho}({\cal S},X)$ is a random closed set. To see absolute integrability, bound
\begin{align*}
\mathbb{E}\big[\|{\cal Q}_{b,\varrho}({\cal S},X)\|_{H}\big] & \leq\mathbb{E}\big[\|\sigma^{-1}({\cal S};X,\varrho)\|_{H}\big]+\mathbb{E}\big[\|X\|_{{\rm op}}\big]\|b\|_{2}.
\end{align*}
Since $\sigma(\cdot\,;\,\cdot,\varrho)$ is a homeomorphism, ${\cal S}\subset\Delta^{J}_{\epsilon}$ almost surely where $\Delta^{J}_{\epsilon}:=\{s \in \mathbb{R}^J : s_j \geq \epsilon, \sum_j s_j \leq 1-\epsilon\}$ is compact, and $X$ is bounded almost surely, it follows $\sigma^{-1}({\cal S};X,\varrho)$ lies in a compact subset of $\mathbb{R}^{J}$ almost surely, and hence $\mathbb{E}\big[\|\sigma^{-1}({\cal S};X,\varrho)\|_{H}\big]<\infty$. Also, Assumption \ref{ass:model}.(i) implies $\mathbb{E}\big[\|X\|_{{\rm op}}\big]\|b\|_{2}<\infty$. Thus it follows that $\mathbb{E}\big[\|{\cal Q}_{b,\varrho}({\cal S},X)\|_{H}\big]<\infty$.

\cite{BMM2011}-Assumption 2.4: For every $b, \varrho$, the random variable $\sigma^{-1}(s^*;X,\varrho)-Xb$ is a measurable selection of ${\cal Q}_{b,\varrho}({\cal S},X)$ by Assumption \ref{ass:model}.(iii).

\cite{BMM2011}-Assumption 2.5: Follows directly from the definition of $\Theta_{\mathrm{sharp}}$.

Applying Theorem~2.1 of \cite{BMM2011}, with their conditioning sigma algebra $\mathcal{G}=\Sigma(Z)$, $w\equiv0$, and ${\cal Q}_{\theta}\equiv{\cal Q}_{b,\varrho}$, yields the result.
\end{proof}

\section{Mathematical details for support function computation}
\label{app:computational_characterization}

\subsection{Details for the simple logit support function}
For concreteness, we illustrate the arguments for the case of market share rankings with some observed shares. Incorporating upper and lower bounds on shares, including the censored share case, leads to an analogous decomposition that follows in a straightforward manner using the approach below.

Given outside share $s^{*}_{0}$, ranking indices $(j_{1},\dots,j_{J})$, and indices of observed shares $\mathcal{J}^O$, the feasible set of utilities $\mathcal{D}$ equals ${\cal L}\cap{\cal R}$, the intersection of inside-share constraints $\mathcal{L}$ and ordering constraints $\mathcal{R}$:
\begin{align*}
\mathcal{L} & :=\bigg\{ d\in\mathbb{R}^{J}:g(d):=\log\bigg(1+\sum^{J}_{j=1}\exp(d_{j})\bigg)=-\log s^{*}_{0}\bigg\}\\
\mathcal{R} & :=\bigg\{ d\in\mathbb{R}^{J}:\frac{1-s^{*}_{0}}{s^{*}_{0}}\geq\frac{\sigma_{j_{1}}(d)}{\sigma_{0}(d)}\geq\cdots\geq\frac{\sigma_{j_{J}}(d)}{\sigma_{0}(d)}\geq\frac{\epsilon}{s^{*}_{0}},\\
 & \hspace{9em}\sigma_{j}(d)/s^{*}_{0}=s_{j}^{*}/s^{*}_{0},\quad\forall j\in\mathcal{J}^O\bigg\}.
\end{align*}
Here $\sigma_{j}(d)$ is the share of product $j$ at utility vector $d$, $j_{r}$ indexes the $r^{{\rm th}}$-ranked product, $\epsilon>0$ is a minimum share bound, and $\mathcal{J}^O$ is the set of indices with observed market shares. In the simple logit model, we have $\sigma_{j}(d)=s^{*}_{0}\exp(d_{j})$. Hence ${\cal R}$ is a bounded polyhedron
\[
\begin{split}{\cal R}=\bigg\{ d\in\mathbb{R}^{J}:{} & \log\frac{1-s^{*}_{0}}{s^{*}_{0}}\geq d_{j_{1}}\geq d_{j_{2}}\geq\cdots\geq d_{j_{J}}\geq\log\frac{\epsilon}{s^{*}_{0}},\\
 & d_{j}=\log\frac{s_{j}^{*}}{s^{*}_{0}},\quad\forall j\in\mathcal{J}^O\bigg\}.
\end{split}
\]

We show that $\overline{{\rm co}}\mathcal{D}$ can be written as the intersection of two convex sets: (1) a sub-level set of the strictly convex function $g$, $\{d:g(d)\leq-\log s^{*}_{0}\}$, and (2) a polyhedron ${\rm co}\mathcal{Y}$ where $\mathcal{Y}$ is a finite set. The set $\mathcal{Y}$ collects two types of points: vertices $y$ of $\mathcal{R}$ with $g(y)>-\log s^{*}_{0}$ and points that are the intersection of $\mathcal{L}$ and edges of $\mathcal{R}$. This implies for any given $\mathcal{D}$ and direction $u$, $\sup_{d\in\mathcal{D}}u'd$ can be evaluated by solving the standard-form convex optimization problem \ref{eq:logit-support-fn-opt}. The mathematical arguments involve basic convex analysis arguments and objects. For background, see, for instance, Chapter A of \citet{hiriartUrrutyLemarechal2001}.

\begin{lem}
    Let $C_{1},C_{2}$ be closed convex sets, $D:=\partial C_{1}\cap C_{2}$. Then ${\rm co}D=C_{1}\cap{\rm co}(({\rm int}C_{1})^{c}\cap C_{2})$.
    \begin{proof}
        ($\subset$): From the observation that $C_1 \cap ({\rm int}C_{1})^{c}\cap C_{2} = \partial C_1 \cap C_{2} = D$, it immediately follows ${\rm co} D \subset C_1 \cap {\rm co}(({\rm int}C_{1})^{c}\cap C_{2})$. \\
        ($\supset$): Let $x\in C_1\cap{\rm co}(({\rm int}C_1)^c\cap C_2)$, so $x=\sum_{i=1}^m\lambda_i x_i$ where $x_i\in({\rm int}C_1)^c\cap C_2$, $\lambda \in \Delta^m$. Convexity of $C_2$ implies $x\in C_2$. If $x\in\partial C_1$, then $x\in D$, and the claim follows. Otherwise, $x\in{\rm int}C_1$, and note each $x_i\notin{\rm int}C_1$. Construct points $y_i \in \partial C_1$ on the segment from $x$ to $x_i$, denoted
        \[
            y_i:=x+\nu_i(x_i-x),\qquad 0<\nu_i\leq1.
        \]
        Convexity of $C_2$ implies $y_i\in C_2$, and hence $y_i\in D$. Now, define $\mu \in \Delta^m$ by
        \[
            \mu_i:=\frac{\lambda_i/\nu_i}
            {\sum_{j=1}^m\lambda_j/\nu_j}.
        \]
        Then, we have that
        \[
            \sum_{i=1}^m\mu_i y_i
            =x+\frac{\sum_{i=1}^m\lambda_i(x_i-x)}
            {\sum_{j=1}^m\lambda_j/\nu_j}
            =x.
        \]
        Hence $x\in{\rm co}D$.
    \end{proof}
\end{lem}

The lemma will be applied to $C_1 = \{d: g(d) \leq -\log s^*_0\}, C_2 = \mathcal{R}$ with $D = \mathcal{D}$. We will then characterize ${\rm co}(({\rm int}C_{1})^{c}\cap C_{2}) = {\rm co}(\{d : g(d) \geq -\log s^*_0\} \cap \mathcal{R})={\rm co} \mathcal{Y}$ and describe the finite set $\mathcal{Y}$ using the following lemma.

\begin{lem}
\label{lem:exterior-extreme-points}
    Let $f:\mathbb{R}^J\to\mathbb{R}$ be continuous and strictly convex, and let $P\subset\mathbb{R}^J$ be a bounded polyhedron. Define
    \[
        S:=\{x\in\mathbb{R}^J:f(x)\geq0\}\cap P.
    \]
    Let ${\rm ext}E$ denote extreme points of set $E$, let ${\rm edge}P$ denote the set of one-dimensional faces of $P$, and define
    \[
        V:=\bigl({\rm ext}P\cap\{x:f(x)\geq0\}\bigr)
        \cup\bigcup_{e\in{\rm edge}P}\bigl(e\cap\{x:f(x)=0\}\bigr).
    \]
    It holds that ${\rm co}S={\rm co}V$ with $|V| < \infty$.
\end{lem}

\begin{proof}
    Let $x\in{\rm ext}S$, and $G \subset P$ be the unique face with $x\in{\rm relint}G$. Suppose for contradiction that $\dim G\geq2$, and define
    \[
        U_G:=\{\tilde{x}\in{\rm relint}G:f(\tilde{x})<0\}.
    \]
    If $U_G=\emptyset$, then ${\rm relint}G\subset S$, so $x$ is the midpoint of two distinct points in $S$, contradicting extremality. Otherwise, $U_G$ is a nonempty, relatively open convex subset of ${\rm aff}G$ that does not contain $x$. The separating hyperplane theorem yields a hyperplane $H$ through $x$ on ${\rm aff}G$ that does not intersect $U_G$. Since $\dim H=\dim G-1\geq1$ and $x\in{\rm relint}G$, we can choose two distinct points in $H\cap{\rm relint}G$ whose midpoint is $x$, contradicting extremality. Thus $\dim G\leq1$.

    If $\dim G=0$, then $x$ is a vertex of $P$ with $f(x)\geq0$. If $\dim G=1$ and $f(x)>0$, continuity gives a segment around $x$ in $G$ on which $f>0$, contradicting extremality. Hence every extreme point in the relative interior of an edge satisfies $f(x)=0$, implying ${\rm ext}S\subset V$. Moreover, by strict convexity of $f$, each edge can only intersect at most two points with $f=0$. Since $P$ is a bounded polyhedron in finite-dimensional space, it has finitely many vertices and edges. It follows that $|V| < \infty$.

    The inclusion ${\rm ext}S\subset V\subset S$ implies ${\rm co} V \subset {\rm co}S$ and ${\rm co}({\rm ext} S) \subset {\rm co}V$. Since ${\rm co} S$ is compact, the extreme points of ${\rm co} S$ belong to ${\rm ext}S$, therefore ${\rm co}S \subset {\rm co}({\rm ext }S) \subset {\rm co}V$. The conclusion that ${\rm co} V = {\rm co}S$ follows.

\end{proof}

\newpage
\section{Estimation Algorithm}
\label{app:algorithm}

\begin{algorithm}[ht!]
\small
\caption{Confidence-set construction}
\label{alg:confidence_set}\label{alg:conf_set}
\begin{algorithmic}[1]

\Statex \textbf{Input:} Constraints on shares, outside shares, observed inside shares, product characteristics $X_t$, and instruments $Z_t$, $t=1,\ldots,T$;
\Statex a demand model, minimum share $\epsilon$, candidate parameter vakue grid $\mathcal B\times{\cal H}$, and significance level $\alpha$.

\Statex \textbf{Step 1: Describe the information in each market.}
\State Construct $\mathcal S_t$ in linear inequality form, using observed ranking, observed shares, share bounds, adding-up constraint, and minimum share $\epsilon$.
\State Choose direction functions $v\in\mathcal V_T$ as in Section~\ref{sec:statistical_inference}.

\Statex \textbf{Step 2: Compute support function values.}
\For{each nonlinear parameter candidate $\eta\in{\cal H}$ and market $t$}
    \State Form the feasible utility set $\mathcal D_t(\eta)=\sigma^{-1}(\mathcal S_t;X_t,\eta)$.
    \For{each $v\in\mathcal V_T$}
        \If{(simple or nested logit) and $v(Z_t) \geq 0$ or simple logit with rankings or bounds}
            \State Use exact convex calculation in Section~\ref{sec:computational_characterization}
        \Else
            \State Compute the largest value of $v(Z_t)'d$ over $d\in\mathcal D_t(\eta)$, following Section~\ref{sec:computational_characterization}.
        \EndIf
        \State Store support values values as $H_{tv}(\eta)$
    \EndFor
\EndFor

\Statex \textbf{Step 3: Test inversion.}
\State Initialize the confidence set $\mathrm{CS}_T\gets\varnothing$.
\For{each $(b,\eta)\in\mathcal B\times{\cal H}$}
    \State Form the market-level moments $m_{tv}(b,\eta)=v(Z_t)'X_tb-H_{tv}(\eta)$.
    \State Apply the CCK test in Section~\ref{sec:statistical_inference} at level $\alpha$, recomputing the statistic and bootstrap critical value for this candidate.
    \If{the test does not reject}
        \State Add $(b,\eta)$ to $\mathrm{CS}_T$.
    \EndIf
\EndFor

\Statex \textbf{Output:} The confidence set $\mathrm{CS}_T$, containing all parameter candidates that are not rejected.

\end{algorithmic}
\end{algorithm}

\FloatBarrier

\section{Additional simulation results}
\label{app:additional_simulation_results}

\subsection{Simple-logit coverage}

Table~\ref{tab:mc-coverage} reports coverage for the simple-logit simulations in Section~\ref{sec:simulations}.
Each design has $100$ replications, with $J\in\{20,50\}$, $T\in\{50,100,200\}$, and $0\%$, $10\%$, or $50\%$ observed inside shares.

\begin{table}[htbp]
\centering
\caption{Simple-logit confidence-set coverage}
\label{tab:mc-coverage}
\begingroup\small\setlength{\tabcolsep}{4pt}
\begin{tabular}{rlrrr}
\toprule
$J$ & Inside observed & $T=50$ & $T=100$ & $T=200$ \\
\midrule
20 & 0\% & 100/100 & 100/100 & 100/100 \\
 & 10\% & 97/100 & 95/100 & 98/100 \\
 & 50\% & 100/100 & 91/100 & 96/100 \\
\addlinespace
50 & 0\% & 100/100 & 100/100 & 100/100 \\
 & 10\% & 99/100 & 98/100 & 94/100 \\
 & 50\% & 96/100 & 100/100 & 97/100 \\
\bottomrule
\end{tabular}

\endgroup
\par\smallskip
\begin{minipage}{0.9\textwidth}
\footnotesize\textit{Note:} Entries count replications in which the nominal $95\%$ confidence set contains the true $\beta=(0.5,-0.5)'$.
Each design has $100$ replications.
\end{minipage}
\end{table}

\subsection{Instrument construction}
\label{app:simulation_instruments}

In the simple-logit simulations, both product characteristics are independent of unobserved demand characteristics and we use $Z_t=X_t$.
There is no endogenous price in this experiment.
For the BLP simulations, we use three instrument specifications, each shared by CG imputation and Moment Inequalities.
Let $f(j)$ denote ownership and define the own-firm-other and rival product sets as
\[
 \mathcal J^o_j=\{\ell\ne j:f(\ell)=f(j)\},
 \qquad \mathcal J^r_j=\{\ell:f(\ell)\ne f(j)\}.
\]
For any exogenous attribute $w$, define characteristic sums and quadratic differentiation terms
\[
 B^o_{jt}(w)=\sum_{\ell\in\mathcal J^o_j}w_{\ell t},
 \qquad B^r_{jt}(w)=\sum_{\ell\in\mathcal J^r_j}w_{\ell t},
\]
\[
 Q^o_{jt}(w)=\sum_{\ell\in\mathcal J^o_j}(w_{\ell t}-w_{jt})^2,
 \qquad Q^r_{jt}(w)=\sum_{\ell\in\mathcal J^r_j}(w_{\ell t}-w_{jt})^2.
\]

With observed marginal costs, we use
\[
 z^{\mathrm{MC}}_{jt}
 =\big(1,x_{jt},mc_{jt},Q^o_{jt}(x),Q^r_{jt}(x),Q^o_{jt}(mc),Q^r_{jt}(mc)\big)'.
\]
The cost and characteristic shocks are independent of unobserved demand characteristics, making these functions valid instruments in the simulated design.
The instrument vector includes cost and characteristic differentiation terms as well as marginal cost itself.

Without observed marginal costs, the BLP specification uses characteristic sums and quadratic differentiation terms:
\[
 z^{\mathrm{BLP}}_{jt}
 =\big(1,x_{jt},B^o_{jt}(x),B^r_{jt}(x),Q^o_{jt}(x),Q^r_{jt}(x)\big)'.
\]
The Gandhi--Houde specification uses the quadratic version without interactions:
\[
 z^{\mathrm{GH}}_{jt}=\big(1,x_{jt},Q^o_{jt}(x),Q^r_{jt}(x)\big)'.
\]
The quadratic terms are included when estimating price dispersion jointly with the two mean coefficients.
No instrument is constructed from realized prices, rankings, or shares.
We standardize nonconstant columns over product--market observations and remove constant or linearly redundant additions.
The resulting BLP instrument vectors have seven, six, and four columns in the observed-cost, BLP, and Gandhi--Houde specifications, respectively.

\subsection{Implementation of the BLP comparison}
\label{app:simulation_implementation}

For the moment inequalities, let $O_m$ select the observed product labels and let $M$ be the number of instrument columns.
We use $\lceil M\sqrt T\rceil$ unit vectors $w$, consisting of positive and negative coordinate vectors supplemented by normalized Gaussian draws.
For each vector, we form $O_mZ_tw$ and its positive part, normalize each nonzero vector, and multiply by masks for the full sample, each half, and each quartile of its unnormalized norm distribution across markets.
Thus directions depend only on instruments and the fixed observed-product labels.
The CCK test uses rejection probability $0.05$, moment-selection tuning size $0.005$, and $1{,}000$ Gaussian market multipliers.

We approximate the support function using $500$ feasible share vectors per market, preserving the observed shares, ranking, and inside-share total.
The same vectors are used for all candidate dispersions and instrument specifications.
BLP demand inversion uses $31$-node Gauss--Hermite quadrature and a forward log-share tolerance of $10^{-12}$.
The maximum over finitely many feasible vectors is a lower approximation to the exact support function and can tighten the inequalities; the reported simulations include this approximation.
The mean-coefficient grid has spacing $0.0025$, and the initial dispersion grid is $\{0,0.025,\ldots,1.5\}$, refined at spacing $0.01$ around the CG Wald range.
The mean grids are centered at the simulation calibration and expanded separately when accepted points approach an artificial boundary.
The dispersion range is extended in increments of $0.5$ when needed.
The numerical safety limits are half-width $8$ for the mean coefficients and dispersion $6$; a set reaching an artificial limit is not reported as complete.
The parameter boundary $\sigma_\alpha=0$ is retained.
All parameter-pair figures project the same accepted joint grid.
The IV experiments use fixed random-number streams derived from master seed $20261118$.

For CG imputation, both the pooled power-law regression and all three demand parameters are refitted in each of $1{,}999$ whole-market bootstrap draws.
The bootstrap covariance is used with a $\chi^2_3$ cutoff to construct the joint $95\%$ confidence ball.
This bootstrap includes estimation error in the imputation step, but does not correct a misspecified power-law relationship.

\subsection{Simulation results}

Table~\ref{tab:blp_iv_parameter_summary} reports average size, coverage, and bias for each parameter under all three instrument specifications.
The table uses the same $52$ replications as the figures, with $15$ or $35$ observed shares in each market.

\begingroup
\setlength{\tabcolsep}{4pt}
\renewcommand{\arraystretch}{1.1}
\begin{table}[!htbp]
\centering
\caption{BLP parameter confidence sets and imputation bias}
\label{tab:blp_iv_parameter_summary}
\footnotesize
\begin{tabular}{llrrrrr}
\toprule
 & & \multicolumn{3}{c}{CG imputation} & \multicolumn{2}{c}{Moment Inequalities} \\
\cmidrule(lr){3-5}\cmidrule(lr){6-7}
Shares & Parameter & Avg. size & Coverage (\%) & Bias & Avg. size & Coverage (\%) \\
\midrule
\multicolumn{7}{l}{\textit{Panel A: Observed marginal costs}} \\
15/50 & $\beta$ & 0.099 & 25.0 & -0.0718 & 0.229 & 100.0 \\
 & $\mu_\alpha$ & 0.175 & 100.0 & -0.0051 & 0.143 & 100.0 \\
 & $\sigma_\alpha$ & 0.256 & 0.0 & 0.7140 & 0.831 & 100.0 \\
\addlinespace
35/50 & $\beta$ & 0.093 & 86.5 & -0.0276 & 0.154 & 100.0 \\
 & $\mu_\alpha$ & 0.086 & 94.2 & 0.0109 & 0.098 & 100.0 \\
 & $\sigma_\alpha$ & 0.305 & 0.0 & 0.3466 & 0.531 & 100.0 \\
\midrule
\multicolumn{7}{l}{\textit{Panel B: BLP instruments}} \\
15/50 & $\beta$ & 0.159 & 100.0 & -0.0008 & 0.860 & 100.0 \\
 & $\mu_\alpha$ & 0.166 & 94.2 & -0.0343 & 0.310 & 100.0 \\
 & $\sigma_\alpha$ & 0.475 & 3.8 & 0.5059 & 2.516 & 100.0 \\
\addlinespace
35/50 & $\beta$ & 0.151 & 100.0 & -0.0012 & 0.322 & 100.0 \\
 & $\mu_\alpha$ & 0.099 & 100.0 & 0.0005 & 0.148 & 100.0 \\
 & $\sigma_\alpha$ & 0.573 & 59.6 & 0.2505 & 1.250 & 100.0 \\
\midrule
\multicolumn{7}{l}{\textit{Panel C: Gandhi--Houde instruments}} \\
15/50 & $\beta$ & 0.159 & 100.0 & -0.0004 & 0.605 & 100.0 \\
 & $\mu_\alpha$ & 0.166 & 94.2 & -0.0346 & 0.226 & 100.0 \\
 & $\sigma_\alpha$ & 0.476 & 5.8 & 0.5045 & 1.710 & 100.0 \\
\addlinespace
35/50 & $\beta$ & 0.151 & 100.0 & -0.0019 & 0.288 & 100.0 \\
 & $\mu_\alpha$ & 0.099 & 100.0 & 0.0008 & 0.135 & 100.0 \\
 & $\sigma_\alpha$ & 0.574 & 55.8 & 0.2528 & 1.080 & 100.0 \\
\bottomrule
\end{tabular}
\par\smallskip
\begin{minipage}{0.9\textwidth}
\footnotesize
Notes: Results for the same 52 replications used in all three instrument comparisons.
Average size is the mean total length of the one-dimensional projection of each nominal 95\% joint confidence set, preserving gaps between accepted intervals.
Coverage is parameterwise, evaluated at the nearest true-parameter grid node using the existing grid convention.
Bias is the mean CG point estimate minus truth.
True parameters are $(\beta,\mu_\alpha,\sigma_\alpha)=(0.5,-3,0.5)$.
\end{minipage}
\end{table}

\endgroup

\subsection{Alternative-instrument comparisons}

\begin{figure}[!htbp]
\centering
\begin{subfigure}{\textwidth}
\centering
\includegraphics[width=\textwidth]{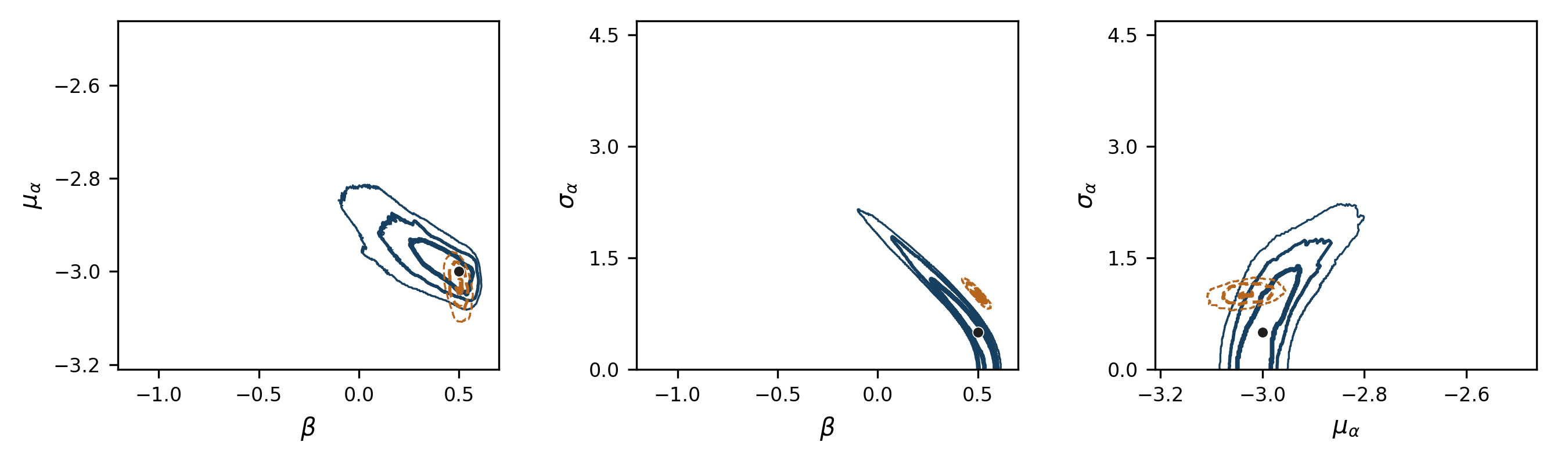}
\caption{15/50 Observed Shares}
\end{subfigure}
\par\medskip
\begin{subfigure}{\textwidth}
\centering
\includegraphics[width=\textwidth]{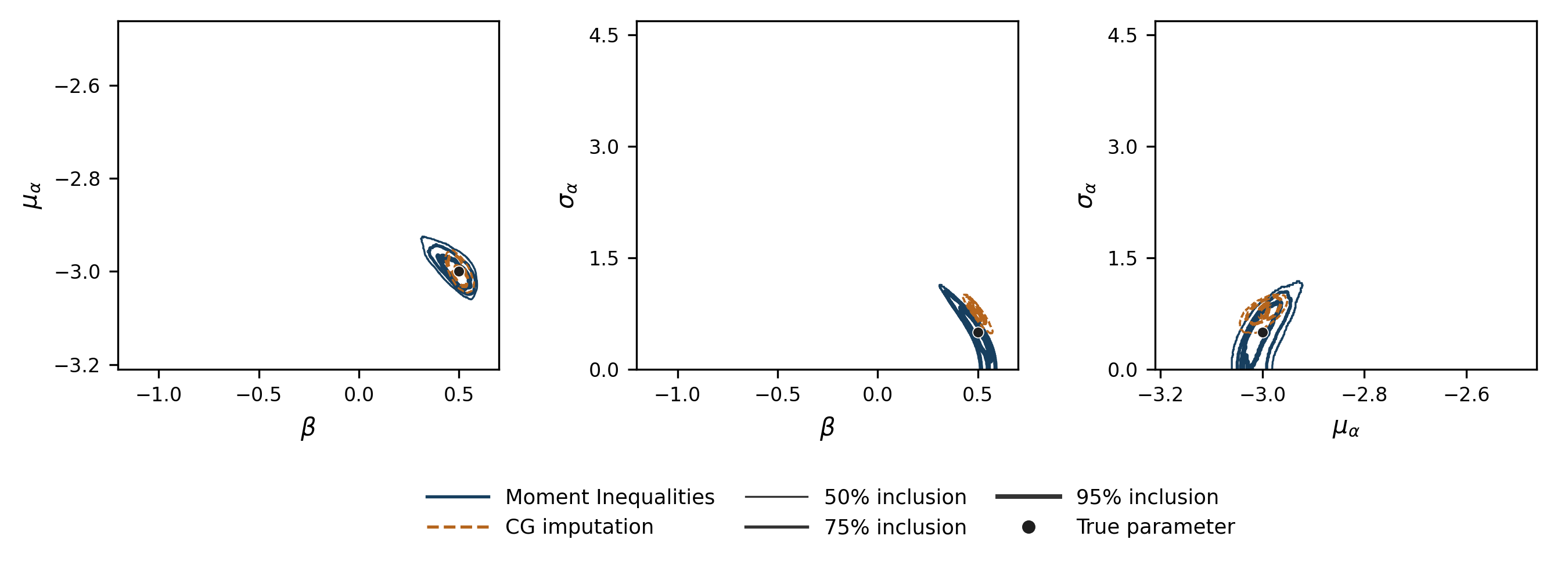}
\caption{35/50 Observed Shares}
\end{subfigure}
\caption{Coverage comparison with BLP instruments}
\label{fig:blp_alt_blp}
\begin{minipage}{0.9\textwidth}
\footnotesize\textit{Note:} Each replication has $50$ products and $100$ markets.
All panels use the same $52$ replications.
Solid curves denote Moment Inequalities and dashed curves denote CG imputation.
Thin, medium, and thick curves denote $50\%$, $75\%$, and $95\%$ inclusion frequencies for projections of nominal $95\%$ joint confidence sets.
Filled dots mark the true parameter pairs.
\end{minipage}
\end{figure}

\begin{figure}[!htbp]
\centering
\begin{subfigure}{\textwidth}
\centering
\includegraphics[width=\textwidth]{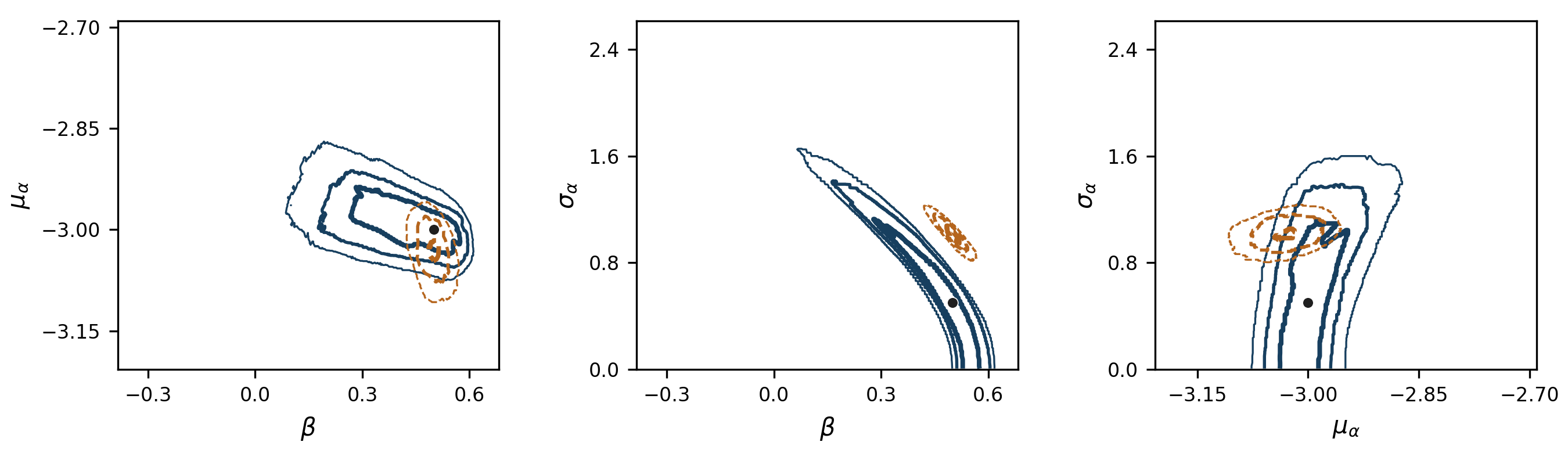}
\caption{15/50 Observed Shares}
\end{subfigure}
\par\medskip
\begin{subfigure}{\textwidth}
\centering
\includegraphics[width=\textwidth]{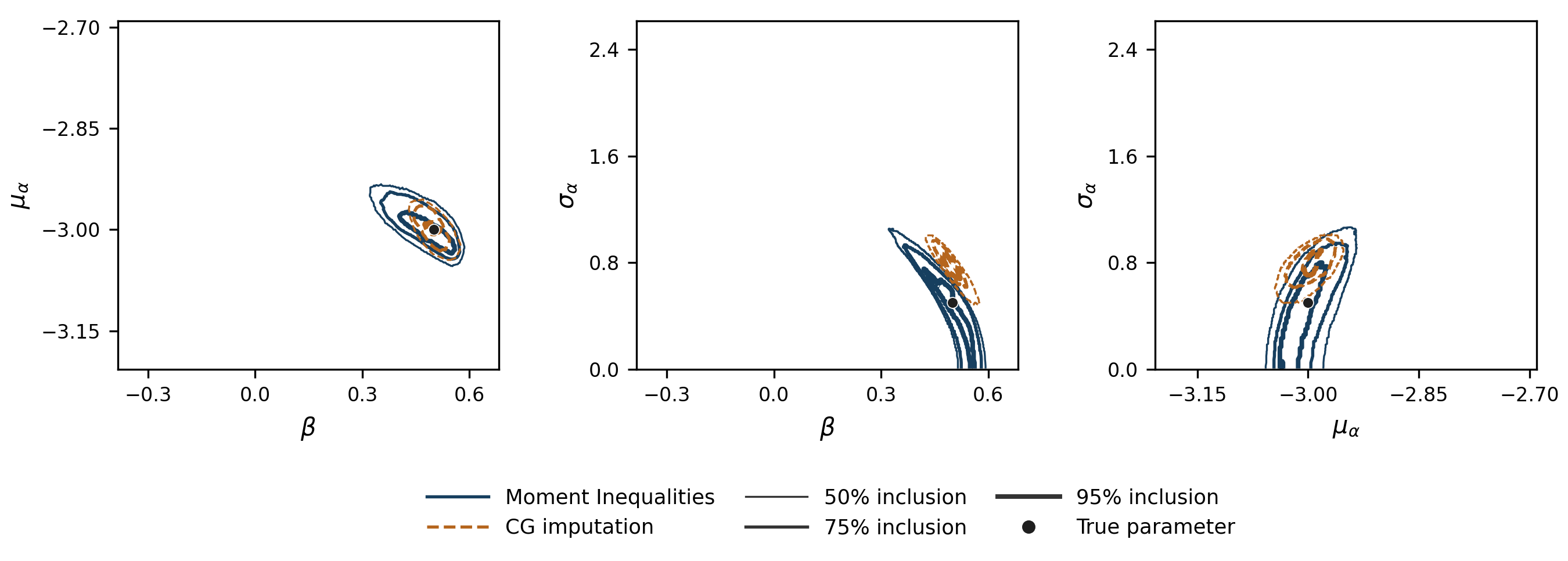}
\caption{35/50 Observed Shares}
\end{subfigure}
\caption{Coverage comparison with Gandhi--Houde instruments}
\label{fig:blp_alt_gh}
\begin{minipage}{0.9\textwidth}
\footnotesize\textit{Note:} Each replication has $50$ products and $100$ markets.
All panels use the same $52$ replications.
Solid curves denote Moment Inequalities and dashed curves denote CG imputation.
Thin, medium, and thick curves denote $50\%$, $75\%$, and $95\%$ inclusion frequencies for projections of nominal $95\%$ joint confidence sets.
Filled dots mark the true parameter pairs.
\end{minipage}
\end{figure}

Figures~\ref{fig:blp_alt_blp} and~\ref{fig:blp_alt_gh} repeat the comparison in Figure~\ref{fig:cg-coverage} using BLP and Gandhi--Houde instruments.
Marginal costs generate prices but are not observed by either estimator.
The figures use the same $52$ replications as the main figure, with the same underlying markets, observed-share sets, and display conventions.

\end{document}